\documentclass[10pt,onecolumn,aps,prd,preprintnumbers,showpacs,superscriptaddress,nofootinbib,amsmath,amssymb,floats,floatfix,showkeys,notitlepage,longbibliography]{revtex4-2}
\usepackage{comment}
\usepackage{lipsum}
\usepackage{graphicx}
\usepackage{subfigure}
\usepackage{amsmath,amssymb,booktabs,amsfonts}
\usepackage{xcolor}
\usepackage{orcidlink}
\usepackage[toc,page]{appendix}
\usepackage[normalem]{ulem}
\usepackage{adjustbox}
\usepackage{sans}
\numberwithin{equation}{section}
\usepackage{mathrsfs}
\usepackage{physics}
\usepackage{bigints}
\usepackage{hyperref}
\hypersetup{colorlinks=true,linkcolor=blue,urlcolor=blue,citecolor=blue}
\usepackage[tracking=true]{microtype}
\usepackage{soul} 
\SetTracking{}{500}
\SetTracking{encoding={*}, shape=sc}{40}
\UseRawInputEncoding 
\allowdisplaybreaks
\usepackage[utf8]{inputenc}
\usepackage{xcolor} 
\usepackage{babel}
\usepackage{etoolbox}
\newcommand{\nn}{\nonumber \\}
\begin{document} \sloppy

\title{An elementary-moment series with a uniform truncation bound \\ for Schwarzschild light deflection}

\author{Reggie C. Pantig \orcidlink{0000-0002-3101-8591}}
\email{rcpantig@mapua.edu.ph}
\affiliation{Physics Department, School of Foundational Studies and Education, Map\'ua University, 658 Muralla St., Intramuros, Manila 1002, Philippines.}

\author{Ali \"Ovg\"un \orcidlink{0000-0002-9889-342X}}
\email{ali.ovgun@emu.edu.tr}
\affiliation{Physics Department, Eastern Mediterranean University, Famagusta, 99628 North
Cyprus via Mersin 10, T\"urkiye.}

\begin{abstract}
In this paper, we examine how many terms is sufficient to compute the deflection of a Schwarzschild light ray to a prescribed absolute accuracy when the ray can pass arbitrarily close to the photon sphere. We separate the logarithmically divergent part of the exact scattering integral and expand the finite part in positive moments. A change of variable reduces each moment to a rational integral. We prove that every finite sum underestimates the bending angle and that its largest truncation error is approached at the photon sphere. We evaluate this supremum as an elementary constant minus a finite sum and give a simpler upper bound that is asymptotically sharp as the truncation order increases. The same moments yield the weak deflection coefficients through cubic order in the mass-to-impact-parameter ratio. Near the photon sphere, we show how logarithmic terms cancel between the elementary part and the first moment, leaving the known critical law with an explicit remainder order. We also derive a local series that avoids subtraction of nearly equal quantities in the moment recurrence and bound the effect of truncating both series.
\end{abstract}

\keywords{Schwarzschild geometry; light bending; photon sphere; null geodesics; series; error bounds}

\maketitle

\section{Introduction}\label{sec1}

A light ray passing a Schwarzschild black hole can wind around it several times before escaping. If we follow the azimuth continuously, each additional turn contributes a full revolution to the bending angle. A small fractional error in a large angle can therefore correspond to an appreciable error in the outgoing direction. An error bound in radians tells us directly how far the computed azimuth can lie from the exact one.

The exact bending angle and the full trajectory provide two starting points for this question. Iyer and Petters expressed the angle as a difference of elliptic integrals and compared expansions about the two ends of the scattering interval \cite{Iyer:2006cn}. A solution in terms of Weierstrass functions follows the orbit through its turning point \cite{Cieslik:2022uki}. Geodesic deviation supplies additional information about neighboring rays and image magnification \cite{Li:2024oke}. For the angle alone, the essential geometrical feature is the unstable circular photon orbit. Its location and stability can also be read from the curvatures of the optical geometry \cite{Qiao:2022jlu,Qiao:2022hfv}.

For an emitting disk, rays reaching the same observer can cross the disk plane different numbers of times. Counting the crossings helps distinguish lensing rings from photon rings \cite{Gralla:2019xty}. Analytical treatments of disk images relate the order of an image to the azimuth accumulated along a ray \cite{Bisnovatyi-Kogan:2022ujt,Tsupko:2022kwi}. For extended emitters, the angular widths and the possible overlap of successive images also matter \cite{Kocherlakota:2024hyq,Tsupko:2025hhf}. The shape and separation of narrow rings have been studied as probes of the metric \cite{Gralla:2020yvo,Wielgus:2021peu,Aratore:2024bro} and through their interferometric signatures \cite{Johnson:2019ljv,Gralla:2020nwp}. The emissivity and thickness of the disk enter the observed intensity \cite{Vincent:2022fwj}. Even a very accurate bending angle supplies only the propagation part of such a calculation.

There are several ways to extract useful information from the turning point. In the weak field one may expand the integrand at fixed limits and then invert the relation between closest approach and impact parameter \cite{Jia:2020xbc}. Sasaki and Suzuki obtained both limiting series from an inhomogeneous Picard--Fuchs equation \cite{Sasaki:2020kmg}. A phase-plane description relates the large-order behavior of the Schwarzschild coefficients to the critical orbit \cite{Pantig:2026zbk}. Near that orbit, separating the terms of lowest degree in the radial polynomial isolates the singular integral \cite{Tsukamoto:2016jzh}. Perturbative inversion also yields expansions in powers and logarithms of the distance to the critical impact parameter \cite{Jia:2020qzt}. The choice of expansion variable affects the accuracy of the leading truncation, even for expressions with the same divergent logarithm \cite{Tsukamoto:2022tmm,Tsukamoto:2022uoz}.

A different question concerns a single approximation across the interval. Amore and Arceo introduced a reference potential and studied the convergence of the resulting integral expansion \cite{Amore:2006pi}. Barlow, Weinstein, and Faber combined information from the two limiting regimes for equatorial Kerr bending \cite{Barlow:2017uty}. An extension to the trajectory treats the azimuth as a function of radius \cite{Beachley:2018tux}. In Schwarzschild geometry, Page used two-point Pad\'e approximants for functions of the angle and the impact parameter \cite{Page:2026xew}. The quantity approximated matters here. An absolute error in an exponential of the angle, for example, can be amplified when one takes its logarithm. For the unwrapped angle we seek a bound with a known sign and a magnitude that can be determined without evaluating the exact integral.

The endpoint conditions also determine which angle is being approximated. For emission at finite radius, simple formulas relating the local emission direction to the observer's direction are useful in ray tracing \cite{DeFalco:2016yox,Poutanen:2019tcd} and polarimetric imaging \cite{Loktev:2021nhk}. The Gauss--Bonnet approach incorporates local directions at both ends of the ray \cite{Ishihara:2016vdc,Ishihara:2016sfv,Ono:2019hkw}. Alternative definitions based on comparison curves or an observer's sky clarify which contributions enter the total deflection \cite{Arakida:2017hrm,Takizawa:2020egm}. Perturbative calculations with finite limits cover a range of asymptotic speeds \cite{Huang:2020trl} and trajectories close to a critical orbit \cite{Duan:2023gvm}. In the absence of asymptotic flatness, the choice of reference geometry and the lens equation require particular care \cite{Lim:2016lqv,Butcher:2016yrs,Takizawa:2020dja}. Examples include asymptotically de Sitter and anti-de Sitter metrics and more general radial falloffs \cite{Li:2021qei,He:2022yhp}.

For a rotating lens the two senses of motion can already be distinguished by the finite-distance bending angle \cite{Ono:2017pie}. Exact Kerr trajectories and lens maps separate radial and polar motion \cite{Gralla:2019ceu,Gralla:2019drh,Cieslik:2023qdc}. Analyses of Kerr--Newman geodesics exhibit the dependence of the turning points on charge, spin and extremality \cite{Hsiao:2019ohy,Wang:2022ouq,Chen:2024oyv}. For rays that make several turns, the same orbit structure enters angular separations and travel times \cite{Hsieh:2021scb,Hsieh:2021rru}. Timelike scattering introduces a speed dependence even in Schwarzschild geometry \cite{Liu:2015zou}, and its finite-distance formulation can be given in terms of a Jacobi metric \cite{Li:2019qyb}. Dispersion in a plasma changes the relation between the orbit and the frequency of the ray \cite{Bisnovatyi-Kogan:2017kii}. We restrict attention to vacuum null geodesics with both ends at infinity.

The number and multiplicity of the radial roots deserve separate attention. A single isolated photon sphere can produce sequences of images that can be studied by iteration of the lens equation \cite{Takizawa:2021gdp}. Rays bent through angles close to odd multiples of \(\pi\) give rise to retrolensing \cite{Tsukamoto:2016oca,Tsukamoto:2017edq}. When rays can turn on either side of a photon sphere, or when more than one photon sphere is accessible, several families of rays can contribute \cite{Tsukamoto:2021fsz,Tsukamoto:2021caq,Guo:2022muy}. Their distinct contributions appear also in retrolensing light curves \cite{Tsukamoto:2021lpm,Tsukamoto:2022vkt}. The Ellis and Bronnikov--Kim geometries illustrate how the bending integral depends on the geometry near a throat \cite{Tsukamoto:2016qro,Tsukamoto:2021apr}. In particular, the usual logarithm can give way to a power law at a marginally unstable orbit \cite{Tsukamoto:2020uay,Tsukamoto:2020bjm,Tsukamoto:2020iez}. Recent treatments of degenerate photon spheres distinguish the multiplicity of the root and the side from which a ray approaches it \cite{Sasaki:2025web,Tsukamoto:2025hbz,Igata:2026ivq}.

For Schwarzschild scattering the outer turning point tends to a double root. The familiar separation of a singular integral leaves a finite contribution, but finiteness alone gives no estimate of the error made by retaining a prescribed number of terms. Can we express that contribution through elementary integrals whose omitted sum has a definite sign? Can we locate the worst error over all returning rays and specify a single truncation order for a given angular tolerance? We also ask how the dependence of the individual integrals on the orbit enters the two asymptotic expansions.

Section \ref{sec2} fixes the scattering geometry and the angular convention. Section \ref{sec3} treats the endpoint subtraction and the evaluation of the moments. Section \ref{sec4} studies uniform convergence and the truncation error. Section \ref{sec5} examines the weak and near-critical limits. Section \ref{sec6} discusses evaluation of the coefficients and propagation of errors. We conclude in Sec. \ref{sec7}. We use geometrized units \(G=c=1\), metric signature \((-+++)\), natural logarithms, nonnegative real square roots and angles in radians.

\section{Null scattering in Schwarzschild geometry}\label{sec2}

Let \(M>0\) denote the mass and \(r\) the areal radius. We take the orbit to lie in the equatorial plane and orient the azimuth \(\phi\) in the direction of motion. In Schwarzschild coordinates \((t,r,\theta,\phi)\), set \(\theta=\pi/2\). In the exterior \(r>2M\), write \(f(r)=1-2M/r\).
The Schwarzschild line element restricted to this plane is \cite{Iyer:2006cn,Pantig:2026zbk}
\[
ds^2=-f(r)\,dt^2+\frac{dr^2}{f(r)}+r^2d\phi^2.
\tag{2.1}\label{eq:metric}
\]
An overdot denotes differentiation with respect to an affine parameter. We take the ray to be future directed. The Killing energy \(E\) and axial angular momentum \(L\) are positive with the chosen orientation.
Conservation of the momenta conjugate to \(t\) and \(\phi\) gives \cite{Tsukamoto:2016jzh,Pantig:2026zbk}
\[
\begin{aligned}
E&=f(r)\dot t, \nn
L&=r^2\dot\phi.
\end{aligned}
\tag{2.2}\label{eq:conserved}
\]
Their ratio \(B=L/E\) is the impact parameter, independent of the affine normalization.
The null condition and its radial first integral are \cite{Tsukamoto:2016jzh,Pantig:2026zbk}
\[
\begin{aligned}
0&=-f(r)\dot t^{\,2}+f(r)^{-1}\dot r^{\,2}+r^2\dot\phi^{\,2}, \nn
\dot r^{\,2}+V_{\rm eff}(r)&=E^2, \nn
V_{\rm eff}(r)&=\frac{L^2}{r^2}\left(1-\frac{2M}{r}\right).
\end{aligned}
\tag{2.3}\label{eq:potential}
\]
The circular orbit is unstable. In the effective-potential description \cite{Qiao:2022hfv,Qiao:2022jlu}, the relevant derivatives are
\[
\begin{aligned}
V_{\rm eff}'(r)&=\frac{2L^2(3M-r)}{r^4}, \nn
V_{\rm eff}''(3M)&=-\frac{2L^2}{81M^4}.
\end{aligned}
\tag{2.4}\label{eq:extrema}
\]
On the outer side of the maximum the potential decreases strictly to zero. We denote the outer turning radius by \(r_0\).
At a turning point the radial velocity vanishes, so the impact parameter and its critical value are \cite{Iyer:2006cn,Tsukamoto:2016jzh}
\[
\begin{aligned}
B(r_0)&=\frac{r_0}{\sqrt{1-2M/r_0}}, \nn
B_c&=B(3M)=3\sqrt{3}\,M.
\end{aligned}
\tag{2.5}\label{eq:impact}
\]
Differentiation exhibits the vanishing slope at the critical orbit,
\[
\frac{dB}{dr_0}=\frac{1-3M/r_0}{(1-2M/r_0)^{3/2}}.
\tag{2.6}\label{eq:slope}
\]
Hence every \(B>B_c\) selects a unique \(r_0>3M\). At equality the incoming ray approaches the circular orbit asymptotically. A smaller impact parameter leads to capture. Throughout the calculation we use only the returning branch.

Let \(I\) be the angular sweep from closest approach to infinity. Time reversal gives the same sweep on the incoming branch.
Dividing the azimuthal velocity by the outgoing radial velocity gives the usual scattering integral \cite{Iyer:2006cn,Tsukamoto:2016jzh}
\[
I=\int_{r_0}^{\infty}\frac{B\,dr}{r^2\sqrt{1-B^2 f(r)/r^2}}.
\tag{2.7}\label{eq:angular}
\]
Introduce \(h=M/r_0\) and \(x=r_0/r\). The orbit interval is \(0<h<1/3\), and we include \(h=0\) by continuity.
The turning condition eliminates \(B\) from the square root \cite{Iyer:2006cn,Amore:2006pi},
\[
1-\frac{B^2f(r)}{r^2}=\frac{1-2h-x^2+2hx^3}{1-2h}.
\tag{2.8}\label{eq:radicand}
\]
Since \(B\,dr/r^2=-dx/\sqrt{1-2h}\), the constant factor cancels. Subtracting the straight-line sweep gives \cite{Iyer:2006cn,Amore:2006pi}
\[
\begin{aligned}
I(h)&=\int_0^1\frac{dx}{\sqrt{P(x,h)}}, \nn
P(x,h)&=1-2h-x^2+2hx^3, \nn
\alpha(h)&=2I(h)-\pi.
\end{aligned}
\tag{2.9}\label{eq:alpha}
\]
We retain every turn in \(\alpha\) by following \(\phi\) continuously through multiples of \(2\pi\). At \(h=0\), the half-sweep is \(\pi/2\), as required for an undeflected ray.

The distinction between a simple and a double root is visible without performing the integral.
\[
\begin{aligned}
P_x(1,h)&=-2(1-3h), \nn
P(x,1/3)&=\frac{(1-x)^2(1+2x)}{3}.
\end{aligned}
\tag{2.10}\label{eq:roots}
\]
The inverse square root is integrable at a simple zero. At the limiting double zero it behaves as \(1/(1-x)\), which explains the logarithmic growth of the sweep. The coefficient of that singularity is local, whereas its finite companion depends on the entire path.

\section{Elementary moments of the regular integral}\label{sec3}

\subsection{Separation at the turning point}

It is convenient to separate the three coefficients of the radial polynomial. We set
\[
\begin{aligned}
s&=2h, \nn
a&=2-6h, \nn
\xi&=1-a.
\end{aligned}
\tag{3.1}\label{eq:parameters}
\]
Thus, \(0<a\leq2\), \(-1\leq\xi<1\) and \(0\leq s<2/3\). The identity \(a+\xi=1\) will be useful at the upper integration limit.
In the variable \(w=1-x\) used for the endpoint subtraction of Tsukamoto \cite{Tsukamoto:2016jzh}, the Schwarzschild polynomial is exactly
\[
P(1-w,h)=aw+\xi w^2-sw^3.
\tag{3.2}\label{eq:cubic}
\]
Retaining the first two terms under the square root defines the singular contribution to the total sweep \cite{Tsukamoto:2016jzh}. In our normalization it is
\[
2J_0(a)=2\int_0^1\frac{dw}{\sqrt{aw+\xi w^2}}.
\tag{3.3}\label{eq:subtract}
\]
The singularity occurs only in the limit \(a\to0^+\). For each returning ray the integral is finite. The subtraction also makes sense for \(\xi<0\), since \(a+\xi w\) lies between \(a\) and unity.

Put \(w=u^2\). The differential \(2u\,du\) cancels the factor \(u\) at the turning point. With \(D(u)=a+\xi u^2\) we obtain
\[
\begin{aligned}
I(h)&=2\int_0^1\frac{du}{\sqrt{D(u)-su^4}}, \nn
J_0(a)&=2\int_0^1\frac{du}{\sqrt{D(u)}}.
\end{aligned}
\tag{3.4}\label{eq:quartic}
\]
To expand about the subtracted term we need a bound that does not deteriorate as \(a\) decreases. On the unit interval,
\[
\begin{aligned}
D(u)&=u^2+a(1-u^2)\geq u^2, \nn
0\leq q(u)&=\frac{su^4}{D(u)}\leq su^2\leq s.
\end{aligned}
\tag{3.5}\label{eq:ratio}
\]
At the turning point the ratio vanishes. Its maximum occurs at the opposite endpoint, where \(D(1)=1\). The small value of \(D(0)\) close to the photon sphere therefore presents no obstacle to expanding the factor \((1-q)^{-1/2}\).

The ordinary binomial expansion used in reference-potential methods \cite{Amore:2006pi} reads, for \(|q|<1\),
\[
\begin{aligned}
(1-q)^{-1/2}&=\sum_{n=0}^{\infty}C_nq^n, \nn
C_n&=\frac{1}{4^n}\binom{2n}{n}.
\end{aligned}
\tag{3.6}\label{eq:binomial}
\]
The choice of the expansion variable is important. In the reference-potential approach a parameter is varied to improve the convergence of the integral expansion \cite{Amore:2006pi}. Here the first two powers at the turning point fix the denominator, and the remaining ratio has a definite sign for every ray.
We subtract the constant term before integrating. At fixed \(u\) this gives
\[
\frac{1}{\sqrt{D-su^4}}-\frac{1}{\sqrt D}=\sum_{n=1}^{\infty}C_n s^n\frac{u^{4n}}{D^{n+1/2}}.
\tag{3.7}\label{eq:subintegrand}
\]
Here \(D\) stands for \(D(u)\). The partial sums increase pointwise, so monotone convergence permits termwise integration. For fixed \(a\), finiteness follows from \(D-su^4\geq(1-s)D\).
For a positive integer \(n\) define the moment
\[
J_n(a)=\int_0^1\frac{u^{4n}\,du}{D(u)^{n+1/2}}.
\tag{3.8}\label{eq:moment}
\]
The exact deflection separates into an elementary term and a series with positive coefficients,
\[
\begin{aligned}
\alpha(h)&=2J_0(a)-\pi+R(h), \nn
R(h)&=4\sum_{n=1}^{\infty}C_n s^n J_n(a).
\end{aligned}
\tag{3.9}\label{eq:identity}
\]
The factor of two in the definition of \(J_0\) accounts for the change from \(w\) to \(u\) in the half-sweep. For the higher moments this factor and the equality of the two radial branches give the prefactor four in \(R\).

\subsection{Real elementary forms}

Set \(z=u/\sqrt{D(u)}\). Since \(dz/du=a/D^{3/2}\) is positive and \(D(1)=1\), the map preserves the endpoints and their order.
Solving for \(u\) gives
\[
\begin{aligned}
u&=\frac{\sqrt a\,z}{\sqrt{1-\xi z^2}}, \nn
D(u)&=\frac{a}{1-\xi z^2}, \nn
\frac{du}{dz}&=\frac{\sqrt a}{(1-\xi z^2)^{3/2}}.
\end{aligned}
\tag{3.10}\label{eq:substitution}
\]
The weight \(du/\sqrt D\) becomes \(dz/(1-\xi z^2)\). We write \(H(\xi)=J_0(a)/2\).
The logarithmic branch of the endpoint integral is the one used near the photon sphere \cite{Tsukamoto:2016jzh}.
Evaluating the rational integral on both sides of \(\xi=0\) gives
\[
H(\xi)=\int_0^1\frac{dz}{1-\xi z^2}=\begin{cases}\operatorname{artanh}\sqrt{\xi}/\sqrt{\xi},&\xi>0,\\[2pt]1,&\xi=0,\\[2pt]\arctan\sqrt{-\xi}/\sqrt{-\xi},&\xi<0.\end{cases}
\tag{3.11}\label{eq:elementary}
\]
The positive branch follows by integrating \((1-y^2)^{-1}\) with \(y=\sqrt{\xi}\,z\). For negative \(\xi\) the corresponding denominator is \(1+y^2\) with \(y=\sqrt{-\xi}\,z\). In particular, \(H(-1)=\pi/4\) and the elementary part alone gives zero deflection at \(h=0\).

Each additional power of \(u^4/D\) contributes a rational factor. Specifically,
\[
\begin{aligned}
\frac{u^4}{D}&=\frac{a z^4}{1-\xi z^2}, \nn
J_n(a)&=a^n\int_0^1\frac{z^{4n}\,dz}{(1-\xi z^2)^{n+1}}.
\end{aligned}
\tag{3.12}\label{eq:rational}
\]
No zero of the denominator lies on the integration interval. At the critical endpoint the change of variable ceases to be invertible, so limits there must be taken with care.

\subsection{Finite reduction of the moments}

For nonnegative integers \(p,k\), introduce the rational integrals
\[
F_{p,k}(\xi)=\int_0^1\frac{z^{2p}\,dz}{(1-\xi z^2)^k}.
\tag{3.13}\label{eq:Fdef}
\]
The desired entry and the starting values of the reduction are
\[
\begin{aligned}
J_n(a)&=a^nF_{2n,n+1}(\xi), \nn
F_{p,0}(\xi)&=\frac{1}{2p+1}, \nn
F_{0,1}(\xi)&=H(\xi).
\end{aligned}
\tag{3.14}\label{eq:initial}
\]
We suppress the common argument \(\xi\) in the recurrence.
To raise the denominator power for \(k\geq2\), differentiate a function with known endpoint values,
\[
\frac{d}{dz}\left[\frac{z}{(1-\xi z^2)^{k-1}}\right]=\frac{2(k-1)}{(1-\xi z^2)^k}-\frac{2k-3}{(1-\xi z^2)^{k-1}}.
\tag{3.15}\label{eq:diff}
\]
The jump of the primitive between zero and one is \(a^{1-k}\). Integration then gives
\[
F_{0,k}=\frac{a^{1-k}+(2k-3)F_{0,k-1}}{2(k-1)}.
\tag{3.16}\label{eq:raise}
\]
For positive \(p,k\) and nonzero \(\xi\), replace \(\xi z^2\) in the numerator by \(1-(1-\xi z^2)\). It follows that
\[
F_{p,k}=\frac{F_{p-1,k}-F_{p-1,k-1}}{\xi}.
\tag{3.17}\label{eq:lower}
\]
Each reduction lowers \(p\) until one reaches a base integral or the row \(p=0\). On that row the denominator power decreases at each step. At \(\xi=0\) no reduction is needed. The original integral reduces to
\[
J_n(1)=\int_0^1u^{4n}\,du=\frac{1}{4n+1}.
\tag{3.18}\label{eq:constant}
\]

The first moment illustrates how the two recurrences combine. Two applications of the numerator reduction give
\[
\begin{aligned}
\xi^2 F_{2,2}&=F_{0,2}-2F_{0,1}+F_{0,0}, \nn
F_{0,2}&=\tfrac12(a^{-1}+H).
\end{aligned}
\tag{3.19}\label{eq:firststeps}
\]
Multiplication by \(a\) yields
\[
J_1(a)=\frac{a+\tfrac12-\tfrac32aH(\xi)}{\xi^2}.
\tag{3.20}\label{eq:first}
\]
Although the expression has an apparent pole, the integral is regular at \(a=1\). The numerator must vanish to second order there. For small \(|\xi|\) the subtraction in the numerator can therefore discard much of the precision of the individual terms.

\section{Uniform convergence and truncation error}\label{sec4}

\subsection{A majorant at the photon sphere}

The binomial series converges uniformly in \(q\) on the closed interval from zero to \(2/3\). Applying that observation to the full integral would overlook a difficulty. The integral of the weight \(D^{-1/2}\) diverges as \(a\to0^+\). We need an integrable bound after the term of order zero has been removed.

For every positive moment, the estimate \(D\geq u^2\) leaves at least one power of \(u\) in the numerator,
\[
\begin{aligned}
&0\leq\frac{u^{4n}}{D^{n+1/2}}\leq u^{2n-1}, \nn
&0<J_n(a)\leq\int_0^1 u^{2n-1}\,du=\frac{1}{2n}.
\end{aligned}
\tag{4.1}\label{eq:majorant}
\]
The rational substitution would map every positive \(u\) to unity at \(a=0\). We take the limit in the original variable instead.
Dominated convergence extends each positive moment continuously to the endpoint,
\[
J_n(0)\equiv\lim_{a\to0^+}J_n(a)=\int_0^1u^{2n-1}\,du=\frac{1}{2n}.
\tag{4.2}\label{eq:endpoint}
\]

Denote the contribution of moment \(n\) by \(T_n(h)=4C_ns^nJ_n(a)\). The coefficient ratio and the preceding integral bound give
\[
\begin{aligned}
\frac{C_{n+1}}{C_n}&=\frac{2n+1}{2n+2}<1, \nn
0\leq T_n(h)&\leq\frac{2C_n}{n}\left(\frac23\right)^n.
\end{aligned}
\tag{4.3}\label{eq:seriesbound}
\]
The series of upper bounds converges by comparison with a geometric series. The Weierstrass test proves absolute and uniform convergence of \(R\), including its continuous extension to \(h=1/3\). In particular, we may evaluate the limiting finite part term by term. The deflection itself has no finite value at that endpoint.

\subsection{The largest error at fixed order}

For a nonnegative integer \(N\), use the convention that an empty sum vanishes and write
\[
\begin{aligned}
\alpha_N(h)&=2J_0(a)-\pi+\sum_{n=1}^N T_n(h), \nn
\mathcal E_N(h)&=\alpha(h)-\alpha_N(h)=\sum_{n=N+1}^{\infty}T_n(h).
\end{aligned}
\tag{4.4}\label{eq:finite}
\]
The error is positive except in the flat limit. Its behavior along the family of orbits follows from the same representation. As \(h\) increases, \(s\) increases and \(D(u)=u^2+a(1-u^2)\) decreases for \(u<1\). Every omitted moment contribution is therefore strictly increasing with \(h\). Because \(B\) decreases along this family, the largest error is approached by rays with impact parameters arbitrarily close to \(B_c\) from above.

Let \(S_N\) be the supremum over returning rays. Passing to the endpoint in the omitted sum yields
\[
S_N=\sup_{0<h<1/3}\mathcal E_N(h)=2\sum_{n=N+1}^{\infty}\frac{C_n}{n}\left(\frac23\right)^n.
\tag{4.5}\label{eq:sup}
\]
To evaluate the whole series, define \(g(y)=\sum_{n=1}^{\infty}C_ny^n/n\) for \(0\leq y<1\). Differentiation on compact subintervals of the disk of convergence gives, for \(y>0\),
\[
g'(y)=\frac{(1-y)^{-1/2}-1}{y}=\frac{1}{\sqrt{1-y}\,(1+\sqrt{1-y})}.
\tag{4.6}\label{eq:genprime}
\]
Substituting \(v=\sqrt{1-y}\) and imposing \(g(0)=0\) gives
\[
g(y)=2\int_{\sqrt{1-y}}^1\frac{dv}{1+v}=2\ln\frac{2}{1+\sqrt{1-y}}.
\tag{4.7}\label{eq:gen}
\]
Evaluating the generating function at the critical argument gives
\[
R_c\equiv\lim_{h\to(1/3)^-}R(h)=2g(2/3)=4\ln(3-\sqrt3).
\tag{4.8}\label{eq:reglimit}
\]
An independent expression for the regular part follows by evaluating the subtracted Schwarzschild integral at the photon sphere \cite{Tsukamoto:2016jzh},
\[
R_c=2\int_0^1\left(\frac{1}{\sqrt{1-2w/3}}-1\right)\frac{dw}{w}=2\ln[6(2-\sqrt3)].
\tag{4.9}\label{eq:comparison}
\]
The apparent pole at the lower limit is removable. The equality of the two constants follows from \((3-\sqrt3)^2=6(2-\sqrt3)\).
Subtracting the retained endpoint terms gives the exact worst absolute truncation error,
\[
S_N=4\ln(3-\sqrt3)-2\sum_{n=1}^{N}\frac{C_n}{n}\left(\frac23\right)^n.
\tag{4.10}\label{eq:worst}
\]
For \(N=0\) the supremum equals \(R_c\), so the same constant bounds the entire finite correction. For any tolerance \(\varepsilon>0\), the condition \(S_N\leq\varepsilon\) is necessary and sufficient for a single order \(N\) to suffice for all returning rays. If \(S_N>\varepsilon\), monotonicity and continuity guarantee a whole interval of impact parameters close to \(B_c\) for which that order fails.

\begin{figure}[htbp]
\centering
\includegraphics[width=0.48\textwidth]{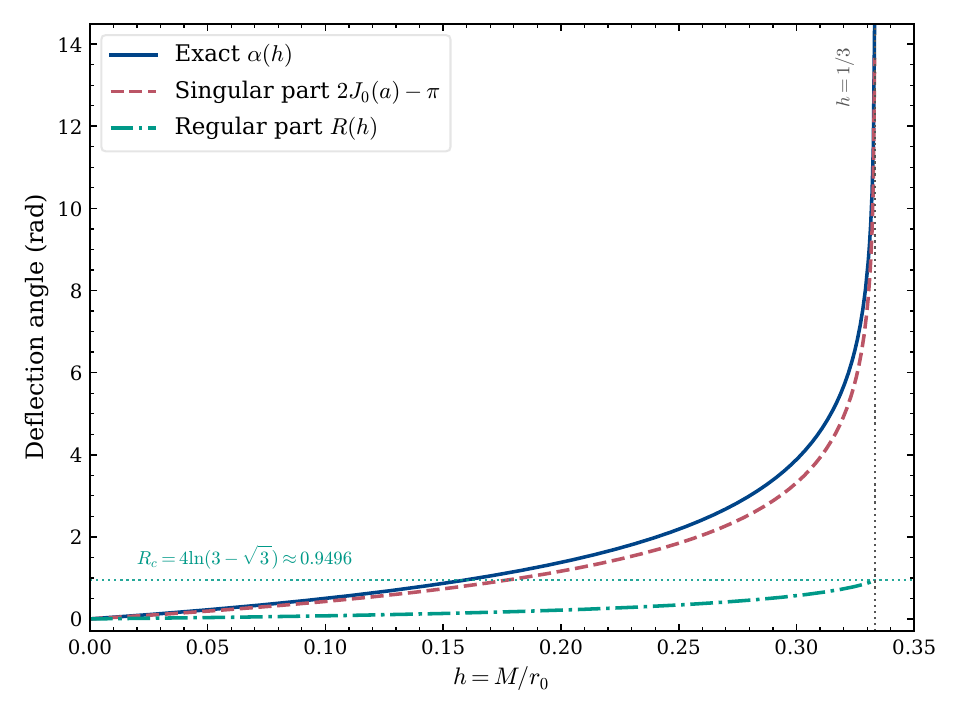}
\includegraphics[width=0.48\textwidth]{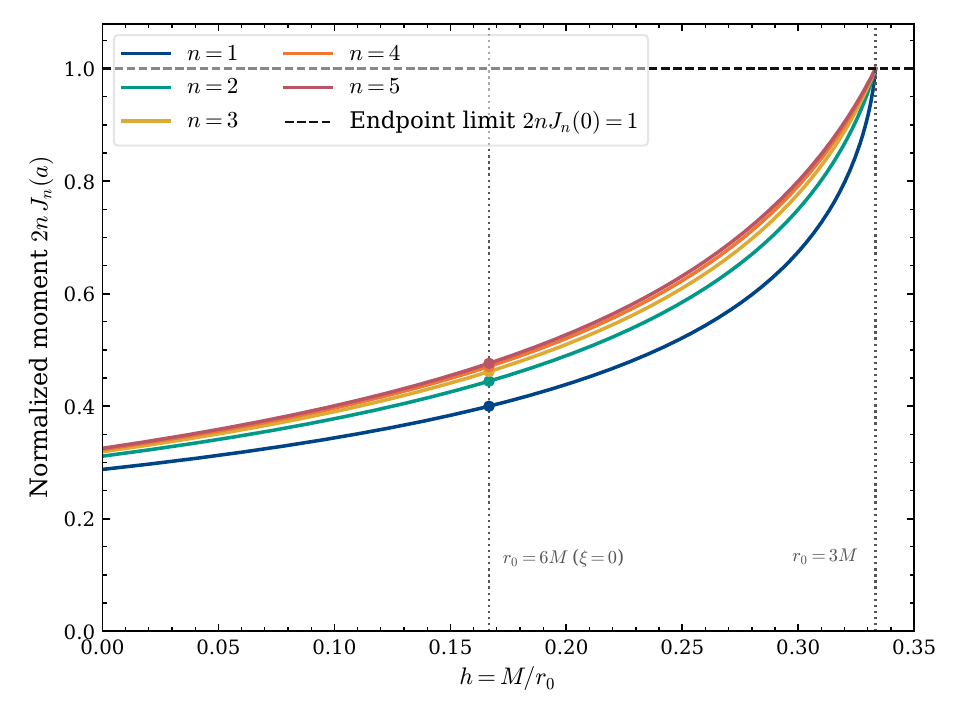}
\caption{Decomposition of the deflection angle and boundedness of the positive moments across \(h=M/r_0\). The left panel displays the exact angle \(\alpha(h)\), the elementary singular part \(2J_0(a)-\pi\), and the regular remainder \(R(h)\) approaching \(R_c=4\ln(3-\sqrt{3})\). The right panel shows the normalized moments \(2n J_n(a)\) for \(n=1,2,3,4,5\), marking the removable-singularity radius \(r_0=6M\) and the photon-sphere limit \(2n J_n(0)=1\).}
\label{fig:decomp}
\end{figure}

Figure \ref{fig:decomp} illustrates the structural separation of the bending angle and the uniform boundedness of the positive moments across the entire returning branch. In the left panel, the elementary contribution \(2J_0(a)-\pi\) tracks the logarithmic divergence of the exact angle \(\alpha(h)\) as \(h\) approaches \(1/3\), while the regular remainder \(R(h)\) increases smoothly and monotonically toward its finite ceiling \(R_c=4\ln(3-\sqrt{3})\approx0.9496\). The right panel shows the normalized moments \(2n J_n(a)\) for \(n=1\) through \(5\). Each curve rises monotonically from the flat limit, passes through the exact rational value \(2n/(4n+1)\) at \(r_0=6M\) where \(\xi=0\), and converges to unity at the photon sphere \(r_0=3M\). Because every positive moment remains bounded by \(1/(2n)\), the geometric factor \(s^n\) ensures uniform convergence of the regular series all the way to the critical boundary.

\subsection{Bounds without subtraction}

Computing a small \(S_N\) from the difference in Eq. \eqref{eq:worst} can cost significant digits. A bound expressed through positive quantities avoids that subtraction. Put \(m=N+1\), the index of the first omitted term.
The ratio of consecutive moment integrands is \(u^4/D\leq u^2\leq1\). In conjunction with the decrease of \(C_n\) this gives
\[
T_{n+1}(h)=4C_{n+1}s^{n+1}\int_0^1\frac{u^{4n}}{D^{n+1/2}}\frac{u^4}{D}\,du\leq sT_n(h).
\tag{4.11}\label{eq:consecutive}
\]
Summing the resulting geometric majorant and retaining the first omitted term as a lower bound yields
\[
T_m(h)\leq\mathcal E_N(h)\leq\frac{T_m(h)}{1-s}.
\tag{4.12}\label{eq:posterior}
\]
Thus, one additional moment gives a two-sided estimate of the error. If no additional integral is desired, we may use \(J_m\leq1/(2m)\).
The first omitted index gives both an orbit-dependent bound and a uniform one,
\[
0\leq\alpha(h)-\alpha_N(h)\leq \frac{2C_m s^m}{m(1-s)}\leq \frac{6C_m}{m}\left(\frac23\right)^m.
\tag{4.13}\label{eq:global}
\]
Since \(C_m\leq1\), the same argument gives the simpler estimate
\[
0\leq\mathcal E_N(h)\leq\frac{2s^{N+1}}{(N+1)(1-s)}\leq\frac{6}{N+1}\left(\frac23\right)^{N+1}.
\tag{4.14}\label{eq:original}
\]
Keeping \(C_m\) tightens both ceilings at the cost of a single step of the binomial recurrence. Adding the orbit-dependent bound in Eq. \eqref{eq:global} to \(\alpha_N\) gives an upper endpoint for the exact angle. The interval is an absolute enclosure in exact arithmetic. Near zero deflection it need not yield a prescribed relative accuracy.

To test the uniform bound in Eq. \eqref{eq:global}, divide the exact tail in Eq. \eqref{eq:sup} by its first term. Reindexing by \(j=n-m\) gives
\[
\frac{mS_N}{2C_m(2/3)^m}=\sum_{j=0}^{\infty}\frac{C_{m+j}}{C_m}\frac{m}{m+j}\left(\frac23\right)^j.
\tag{4.15}\label{eq:normalized}
\]
For each fixed \(j\), the two ratios tend to unity as \(m\) increases. Each summand is bounded by \((2/3)^j\), so dominated convergence gives a limit of three for the sum.
Consequently, the orbit-independent bound is asymptotically sharp,
\[
\lim_{N\to\infty}\frac{S_N}{6C_m(2/3)^m/m}=1.
\tag{4.16}\label{eq:sharp}
\]
For a ray far from the photon sphere the orbit-dependent bound can be much smaller. Its ratio to the uniform bound is \((3s/2)^m/[3(1-s)]\), which decreases geometrically at fixed \(s<2/3\).
A sufficient stopping rule for a prescribed angular tolerance on the entire interval is
\[
N_{\rm suff}(\varepsilon)=\min\left\{N\in\mathbb Z_{\geq0}:\frac{6 C_{N+1}}{N+1}\left(\frac23\right)^{N+1}\leq\varepsilon\right\}.
\tag{4.17}\label{eq:stopping}
\]
The test uses only the tolerance and a recurrence for positive numbers. It can require more terms than the exact criterion based on \(S_N\).

\begin{figure}[htbp]
\centering
\includegraphics[width=0.48\textwidth]{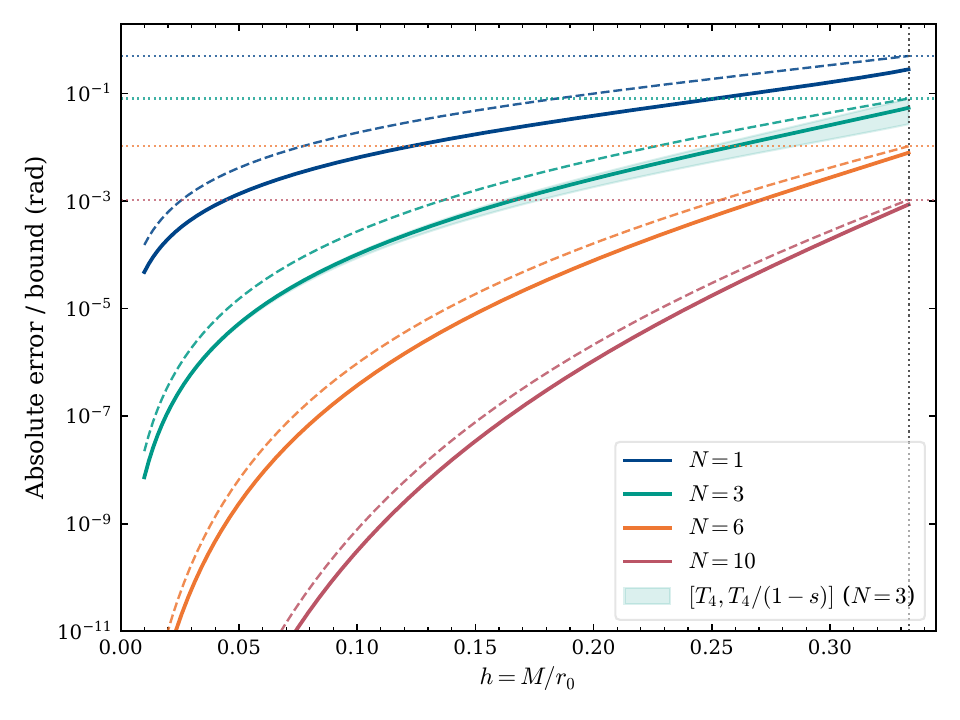}
\includegraphics[width=0.48\textwidth]{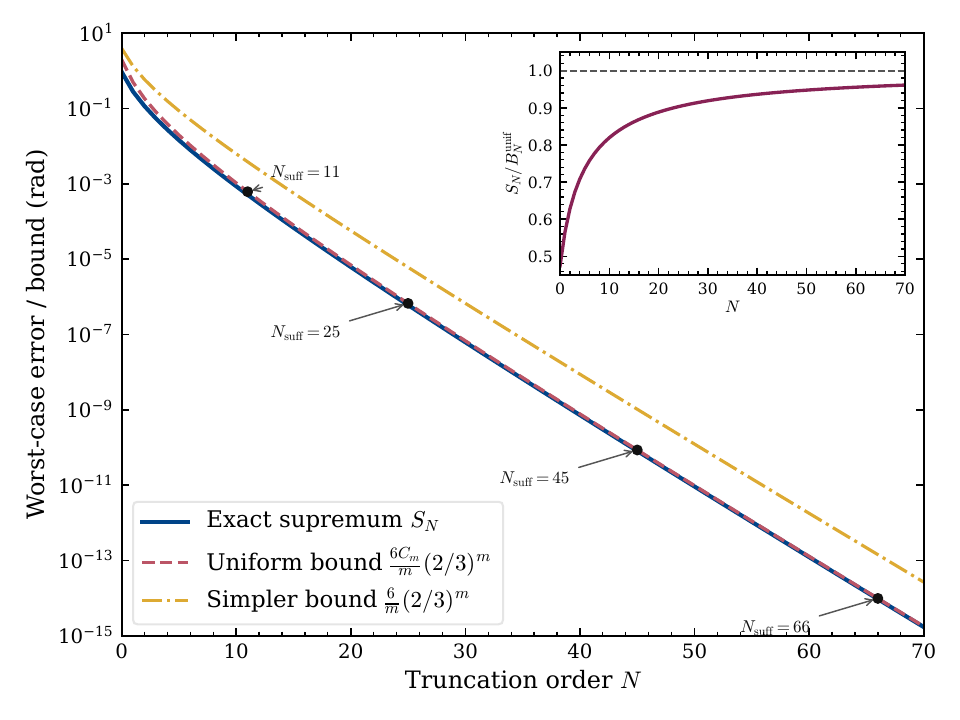}
\caption{Truncation error and uniform bounds for the elementary-moment series. The left panel compares the exact error \(\mathcal E_N(h)\) (solid), the orbit-dependent bound \(2C_m s^m/[m(1-s)]\) (dashed), and the uniform ceiling \(6C_m(2/3)^m/m\) (dotted) for \(N=1,3,6,10\), together with the two-sided bracket \([T_4,T_4/(1-s)]\) for \(N=3\). Meanwhile, the right panel compares \(S_N\), the uniform bound, and the simpler bound \(6(2/3)^m/m\) versus \(N\), with annotated stopping orders \(N_{\rm suff}\) and an inset displaying the asymptotic sharpness ratio.}
\label{fig:bounds}
\end{figure}

Figure \ref{fig:bounds} displays the orbit dependence of the truncation error and the global behavior of the uniform bounds. The panel on the left shows the exact error \(\mathcal E_N(h)\) increases monotonically with \(h\) for each fixed order \(N\), confirming that the worst absolute error occurs arbitrarily close to the photon sphere. Away from \(h=1/3\), the orbit-dependent bound \(2C_m s^m/[m(1-s)]\) falls geometrically below the horizontal uniform ceiling, while the shaded two-sided bracket \([T_4,T_4/(1-s)]\) for \(N=3\) demonstrates how a single additional moment encloses \(\mathcal E_N(h)\) tightly across the interval. The right panel compares the exact supremum \(S_N\), the uniform bound \(6C_m(2/3)^m/m\), and the simpler bound \(6(2/3)^m/m\) as functions of \(N\), annotating the sufficient stopping orders \(N_{\rm suff}=11,25,45,\) and \(66\) for angular tolerances of \(10^{-3},10^{-6},10^{-10},\) and \(10^{-14}\) radians. As shown in the inset, the ratio of \(S_N\) to the uniform bound rises steadily toward unity, confirming the asymptotic sharpness established in Eq. \eqref{eq:sharp}.

\section{Weak deflection and the photon-sphere limit}\label{sec5}

\subsection{Collecting powers of the inverse turning radius}

At small \(h\), retaining three positive moments does not by itself give the cubic Taylor polynomial. Even \(J_0\) depends on \(h\). To put all moments on the same footing, set \(\mathcal J_0=J_0/2\) and \(\mathcal J_n=J_n\) for \(n\geq1\). Write \(U(u)=2-u^2\) and \(V(u)=6(1-u^2)\).
The common integral and the series for the total sweep become
\[
\begin{aligned}
\mathcal J_n&=\int_0^1\frac{u^{4n}\,du}{[U(u)-hV(u)]^{n+1/2}}, \nn
\alpha(h)+\pi&=4\sum_{n=0}^{\infty} C_n(2h)^n\mathcal J_n.
\end{aligned}
\tag{5.1}\label{eq:common}
\]
The ratio \(V/U\) lies between zero and three. The generalized binomial expansion for each fixed \(n\) is therefore absolutely and uniformly convergent in \(u\) for \(|h|\leq h_*<1/3\). Write \((b)_k\) for the rising factorial, defined by \((b)_0=1\) and \((b)_{k+1}=(b+k)(b)_k\).
Expanding each moment under the integral gives
\[
\mathcal J_n=\sum_{k=0}^{\infty}\frac{(n+\tfrac12)_k}{k!}h^k\int_0^1\frac{u^{4n}V(u)^k}{U(u)^{n+k+1/2}}\,du.
\tag{5.2}\label{eq:weakmom}
\]
For any fixed nonnegative order \(p\), the omitted moments satisfy
\[
0\leq\alpha-\alpha_p\leq\frac{2C_{p+1}(2h)^{p+1}}{(p+1)(1-2h)}.
\tag{5.3}\label{eq:weakerror}
\]
The last expression is of order \(h^{p+1}\) as \(h\to0^+\). Taylor expansion through degree \(p-n\) in each of the finitely many remaining moments leaves an error of the same order after multiplication by \(h^n\). We can thus compute a given coefficient without interchanging two infinite sums.

Let \(A_\ell\) denote the coefficient of \(h^\ell\) in the deflection for \(\ell\geq1\). Setting \(k=\ell-n\) and using \(C_n=(1/2)_n/n!\) gives
\[
C_n\frac{(n+\tfrac12)_{\ell-n}}{(\ell-n)!}=C_\ell\binom{\ell}{n}.
\tag{5.4}\label{eq:combine}
\]
The finite sum is now an ordinary binomial,
\[
\begin{aligned}
A_\ell&=4 C_\ell\int_0^1\frac{du}{U^{\ell+1/2}}\sum_{n=0}^{\ell}\binom{\ell}{n}(2u^4)^n V^{\ell-n} \nn
&=4 C_\ell\int_0^1\left(\frac{V+2u^4}{U}\right)^\ell\frac{du}{\sqrt U}.
\end{aligned}
\tag{5.5}\label{eq:grouped}
\]
The contribution of \(V\) in the numerator records the variation of the moments with closest approach. Omitting it would already change the linear coefficient. At \(h=0\), the variable in Eq. \eqref{eq:substitution} reduces to \(z=u/\sqrt{2-u^2}\).
Using \(u^2=2z^2/(1+z^2)\) gives
\[
\begin{aligned}
\frac{du}{\sqrt U}&=\frac{dz}{1+z^2}, \nn
\frac{V+2u^4}{U}&=3(1-z^2)+\frac{4z^4}{1+z^2}=\frac{3+z^4}{1+z^2}.
\end{aligned}
\tag{5.6}\label{eq:weakmap}
\]
We need only one rational integral at each order,
\[
A_\ell=4C_\ell\int_0^1\frac{(3+z^4)^\ell}{(1+z^2)^{\ell+1}}\,dz.
\tag{5.7}\label{eq:coefficient}
\]
For an explicit evaluation put \(W=1+z^2\) and \(P_k^*=\int_0^1 W^{-k}\,dz\). The base value is \(P_1^*=\pi/4\). The same differentiation that gave Eq. \eqref{eq:raise}, now with \(\xi=-1\), yields for \(k\geq2\)
\[
P_k^*=\frac{2^{1-k}+(2k-3)P_{k-1}^*}{2(k-1)}.
\tag{5.8}\label{eq:pk}
\]
Applying this recurrence through the fourth power gives
\[
\begin{aligned}
P_2^*&=\frac14+\frac{\pi}{8}, \nn
P_3^*&=\frac14+\frac{3\pi}{32}, \nn
P_4^*&=\frac{11}{48}+\frac{5\pi}{64}.
\end{aligned}
\tag{5.9}\label{eq:pvalues}
\]
Expanding \(3+z^4=W^2-2W+4\) and integrating the polynomial pieces gives
\[
\begin{aligned}
A_1/2&=1-2P_1^*+4P_2^*, \nn
2A_2/3&=-\frac83+12P_1^*-16P_2^*+16P_3^*, \nn
4A_3/5&=\frac{268}{15}-56P_1^*+96P_2^*-96P_3^*+64P_4^*.
\end{aligned}
\tag{5.10}\label{eq:coefficients}
\]
Substituting the recurrence reproduces the established closest-approach expansion \cite{Iyer:2006cn,Jia:2020xbc}
\[
\alpha(h)=4h+\left(\frac{15\pi}{4}-4\right)h^2+\left(\frac{122}{3}-\frac{15\pi}{2}\right)h^3+\mathcal{O}(h^4).
\tag{5.11}\label{eq:weakh}
\]
The impact parameter can be specified at infinity without locating the turning point. Set \(\mu=M/B\). The relation \(\mu=h\sqrt{1-2h}\) has unit derivative at \(h=0\), so it has a local analytic inverse.
Equating coefficients through third order yields
\[
\begin{aligned}
\mu&=h-h^2-\tfrac12 h^3+\mathcal{O}(h^4), \nn
h&=\mu+\mu^2+\tfrac52\mu^3+\mathcal{O}(\mu^4).
\end{aligned}
\tag{5.12}\label{eq:inverse}
\]
The quadratic coefficient becomes \(A_2+A_1\), and the cubic one becomes \(A_3+2A_2+5A_1/2\). In particular, the terms containing \(\pi\) cancel at cubic order.
We recover the Schwarzschild weak deflection law \cite{Iyer:2006cn,Sasaki:2020kmg,Pantig:2026zbk}
\[
\alpha(B)=4\mu+\frac{15\pi}{4}\mu^2+\frac{128}{3}\mu^3+\mathcal{O}(\mu^4).
\tag{5.13}\label{eq:weakB}
\]
Here \(\alpha(B)\) denotes the same angle parametrized by \(B\). The leading term is dimensionless, as are the two corrections. The one-sided bound on the moment sum need not be the error bound of its Taylor polynomial, since the latter also truncates the dependence of every retained moment on \(h\).

\subsection{Cancellation at the critical endpoint}

The continuity of \(R\) suffices to determine the finite constant accompanying the critical logarithm. To estimate the first omitted order we must do more. Differentiation of the first moment at \(a=0\) would give a nonintegrable term, so we treat it together with the elementary part. Define \(\Lambda=\ln(4/a)\) and take \(a\to0^+\).
For positive \(\xi\), the identity \(1-\sqrt{1-a}=a/(1+\sqrt{1-a})\) gives
\[
H(1-a)=\frac{2\ln(1+\sqrt{1-a})-\ln a}{2\sqrt{1-a}}.
\tag{5.14}\label{eq:hlog}
\]
Expanding the smooth factors and then using Eq. \eqref{eq:first}, we find
\[
\begin{aligned}
4H(1-a)&=2\Lambda+a(\Lambda-1)+\mathcal{O}(a^2\Lambda), \nn
J_1(a)&=\tfrac12+a\left(2-\tfrac34\Lambda\right)+\mathcal{O}(a^2\Lambda).
\end{aligned}
\tag{5.15}\label{eq:pair}
\]
Since \(s=(2-a)/3\), the first positive term and its sum with the elementary contribution read
\[
\begin{aligned}
T_1&=\tfrac23+a\left(\tfrac73-\Lambda\right)+\mathcal{O}(a^2\Lambda), \nn
4H+T_1&=2\Lambda+\tfrac23+\tfrac43a+\mathcal{O}(a^2\Lambda).
\end{aligned}
\tag{5.16}\label{eq:cancel}
\]
The two terms in \(a\Lambda\) cancel. Although the regular integral has a finite endpoint value, its slope with respect to \(a\) is singular. Replacing it by its endpoint value too early would leave a spurious logarithmic correction.

To keep the endpoint derivative distinct from differentiation with respect to \(h\), write \(d_n=C_n(2/3)^n\) and define
\[
\mathcal T_n(a)=T_n\!\left(\frac{2-a}{6}\right)=4d_n(1-a/2)^n J_n(a).
\tag{5.17}\label{eq:orbitterm}
\]
For \(n\geq2\) the derivative of the moment integrand is bounded in magnitude by \((n+1/2)u^{2n-3}(1-u^2)\). The bound is integrable, so differentiation from the right is justified.
Integrating the derivative at the endpoint gives
\[
\begin{aligned}
J_n'(0)&=-\left(n+\tfrac12\right)\int_0^1 u^{2n-3}(1-u^2)\,du \nn
&=-\frac{n+\tfrac12}{2n(n-1)}.
\end{aligned}
\tag{5.18}\label{eq:momentprime}
\]
Differentiating both orbit-dependent factors produces a telescoping difference,
\[
\begin{aligned}
-\mathcal T_n'(0)&=4d_n\left[\frac{n}{2}J_n(0)-J_n'(0)\right] \nn
&=d_n\left(1+\frac{3}{n-1}-\frac1n\right) \nn
&=\frac{3n}{n-1}d_n-\frac{3(n+1)}{n}d_{n+1}.
\end{aligned}
\tag{5.19}\label{eq:telescope}
\]
Indeed, \(d_{n+1}/d_n=(2n+1)/[3(n+1)]\), and the final boundary term tends to zero geometrically. Summation up to an integer \(p\geq2\) makes the two boundary terms explicit,
\[
\sum_{n=2}^{p}\mathcal T_n'(0)=-6d_2+\frac{3(p+1)}{p}d_{p+1}.
\tag{5.20}\label{eq:partialprime}
\]
Since \(d_2=1/6\), the sum tends to \(-1\).

To justify the order of the summed remainder, first take \(n\geq3\). Two differentiations under the integral give the estimate
\[
\begin{aligned}
0\leq J_n''(a)&\leq\left(n+\tfrac12\right)\left(n+\tfrac32\right)\int_0^1u^{2n-5}(1-u^2)^2\,du \nn
&=\frac{(n+\tfrac12)(n+\tfrac32)}{n(n-1)(n-2)}.
\end{aligned}
\tag{5.21}\label{eq:second}
\]
The bounds on \(J_n\), \(|J_n'|\) and \(J_n''\), together with the product rule, bound \(|\mathcal T_n''|\) by an orbit-independent constant times \(n d_n\) near zero. The sum of these bounds is finite. Taylor's theorem then gives a total remainder of order \(a^2\) for \(n\geq3\).

For \(n=2\) the preceding majorant would contain a nonintegrable \(1/u\) term. Split its integral at \(u=\sqrt a\). On the lower interval use \(D\geq a\), and on the upper one use \(D\geq u^2\).
For \(0<a<1\) the resulting estimate is
\[
0\leq J_2''(a)\leq\frac{35}{4}\left(a^{-9/2}\int_0^{\sqrt a}u^8\,du+\int_{\sqrt a}^1\frac{du}{u}\right)=\frac{35}{4}\left(\frac19-\frac12\ln a\right).
\tag{5.22}\label{eq:exceptional}
\]
The integral form of the Taylor remainder now gives
\[
\begin{aligned}
J_2(a)-J_2(0)-aJ_2'(0)&=\int_0^a(a-v)J_2''(v)\,dv, \nn
\int_0^a(a-v)|\ln v|\,dv&=a^2\left(\frac34-\frac12\ln a\right).
\end{aligned}
\tag{5.23}\label{eq:twice}
\]
The first integral converges because the logarithm is integrable at zero. Thus, the exceptional term contributes at most a remainder of order \(a^2\Lambda\).
With \(S_0\) from Eq. \eqref{eq:worst} and \(\mathcal T_1(0)=2/3\), the sum is
\[
\sum_{n=2}^{\infty}\mathcal T_n(a)=S_0-\tfrac23-a+\mathcal{O}(a^2\Lambda).
\tag{5.24}\label{eq:summed}
\]
Combining this tail with Eq. \eqref{eq:cancel} gives the expansion of Iyer and Petters \cite{Iyer:2006cn}, whose distance variable from the photon sphere is \(a/2\),
\[
\alpha=2\ln\frac4a+4\ln(3-\sqrt3)-\pi+\frac a3+\mathcal{O}(a^2\Lambda).
\tag{5.25}\label{eq:criticala}
\]
The logarithm comes from a neighborhood of the turning point. The additive term \(4\ln(3-\sqrt3)\) requires the entire regular integral. Only the first moment participates in the logarithmic cancellation. Every positive moment contributes to the coefficient of \(a\).

\subsection{Closest approach and impact parameter}

Let \(\delta=r_0/(3M)-1\) and \(\eta=B/B_c-1\). Both are positive and tend to zero at the critical orbit.
Since \(a=2\delta/(1+\delta)\), expressing the logarithm in terms of \(\delta\) adds \(2\ln(1+\delta)\).
Using \(4(3-\sqrt3)^4=144(7-4\sqrt3)\), we recover the expansion of Iyer and Petters \cite{Iyer:2006cn} in the variable \(\delta\),
\[
\alpha(r_0)=-2\ln\delta+\ln[144(7-4\sqrt3)]-\pi+\frac83\delta+\mathcal{O}(\delta^2|\ln\delta|).
\tag{5.26}\label{eq:criticalr}
\]
To see how the linear term enters the impact-parameter expansion, we need the relation between the two variables through cubic order.
The exact turning condition gives
\[
\begin{aligned}
1+\eta&=\sqrt{\frac{(1+\delta)^3}{1+3\delta}}=\frac{1}{(1-a/2)\sqrt{1+a}}, \nn
\eta&=\frac38 a^2-\frac18 a^3+\mathcal{O}(a^4).
\end{aligned}
\tag{5.27}\label{eq:eta}
\]
Factoring out the quadratic term before taking the logarithm yields
\[
\ln\eta=2\ln a+\ln(3/8)-\frac a3+\mathcal{O}(a^2).
\tag{5.28}\label{eq:logeta}
\]
The term \(a/3\) in Eq. \eqref{eq:criticala} is precisely the linear term in \(-\ln\eta\). There is no residual correction of order \(\sqrt{\eta}\). Moreover, \(a^2\Lambda\) is of order \(\eta|\ln\eta|\).
We recover the familiar critical deflection law with its first omitted order \cite{Iyer:2006cn,Tsukamoto:2016jzh,Sasaki:2020kmg,Tsukamoto:2022tmm}
\[
\alpha(B)=-\ln\eta+\ln[216(7-4\sqrt3)]-\pi+\mathcal{O}(\eta|\ln\eta|).
\tag{5.29}\label{eq:criticalB}
\]
The change from a logarithmic coefficient of two to one reflects the minimum of \(B(r_0)\). To leading order, an extra revolution requires the fractional excess of impact parameter above criticality to fall by a factor \(e^{2\pi}\). The same absolute angular tolerance can still be imposed on the moment sum without increasing its order as the ray completes more turns.

\begin{figure}[htbp]
\centering
\includegraphics[width=0.48\textwidth]{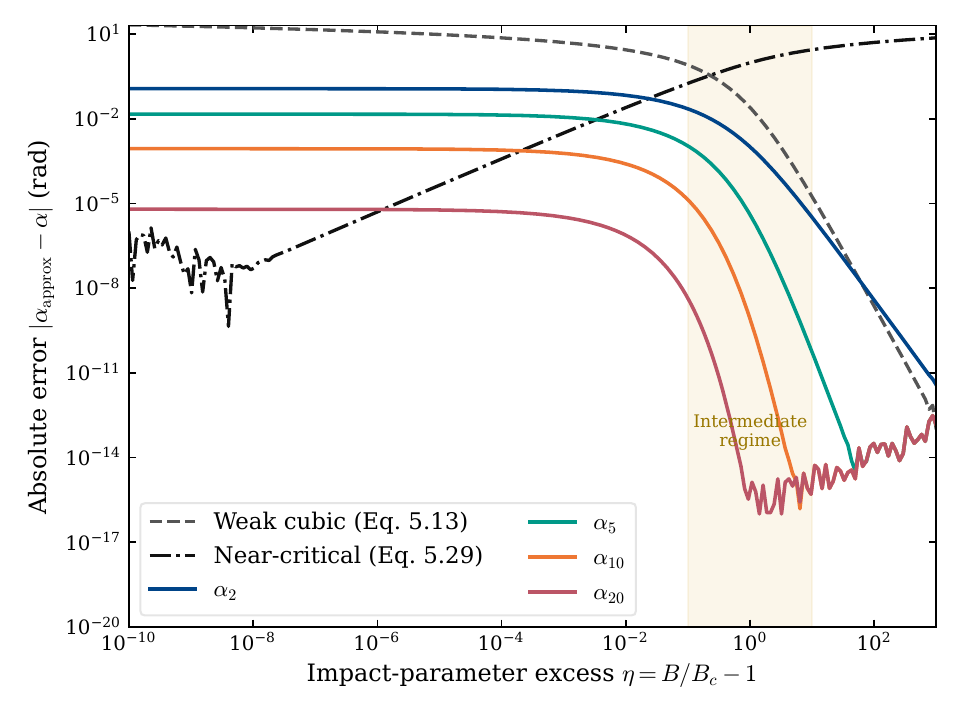}
\includegraphics[width=0.48\textwidth]{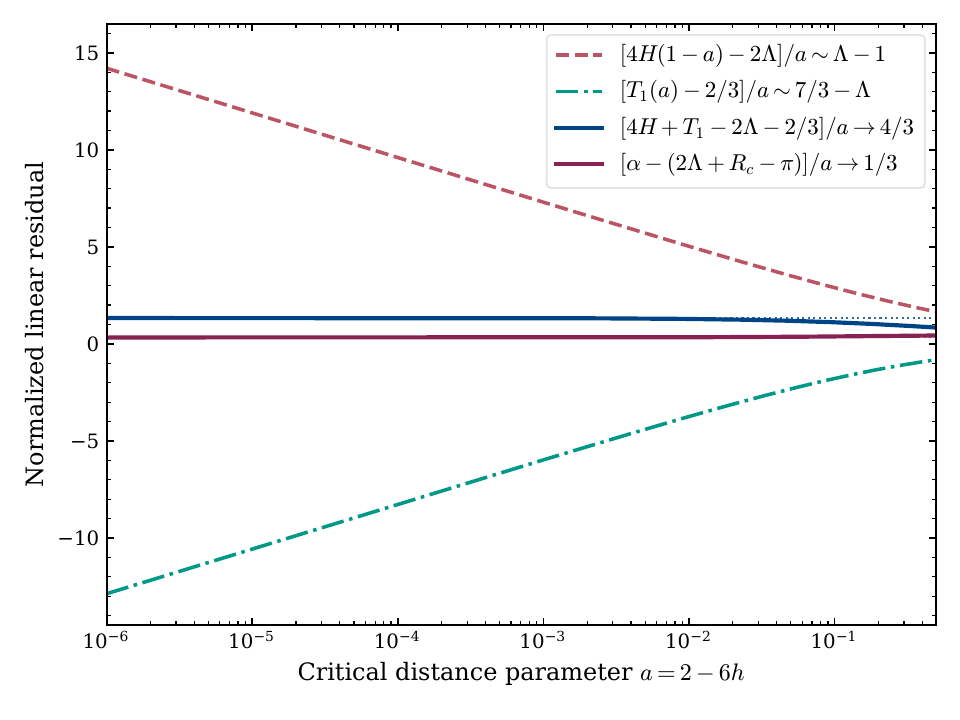}
\caption{All-regime accuracy and near-critical logarithmic cancellation. Left panel shows absolute errors against \(\eta=B/B_c-1\) for the weak cubic expansion of Eq. \eqref{eq:weakB}, the near-critical law of Eq. \eqref{eq:criticalB}, and the moment sums \(\alpha_N\) with \(N=2,5,10,20\). Right panel plots the normalized linear residuals of \(4H(1-a)\), \(T_1(a)\), their sum \(4H+T_1\), and the full angle \(\alpha\) versus \(a=2-6h\), illustrating the cancellation of \(a\ln(4/a)\) and the limiting slopes \(4/3\) and \(1/3\).}
\label{fig:regimes}
\end{figure}

Figure \ref{fig:regimes} compares the global accuracy of the moment series against the two asymptotic laws and illustrates the logarithmic cancellation at the photon sphere. In the left panel, the cubic weak-deflection polynomial of Eq. \eqref{eq:weakB} degrades as \(\eta\) decreases toward unity, whereas the leading critical law of Eq. \eqref{eq:criticalB} loses accuracy for larger \(\eta\), leaving an intermediate region around \(\eta\sim 10^{-1}\) to \(10\) where both asymptotic formulas exhibit substantial errors. By contrast, each fixed-order sum \(\alpha_N\) maintains a flat, uniform error ceiling down to \(\eta=10^{-10}\) and improves rapidly in the weak-field tail. The right panel resolves the near-critical slope as \(a\to 0^+\). Taken individually, the normalized linear residuals of \(4H(1-a)\) and \(T_1(a)\) diverge with opposite logarithmic slopes \(\Lambda-1\) and \(7/3-\Lambda\), respectively. Their sum cancels the \(a\Lambda\) term and approaches \(4/3\), and adding the telescoping tail of moments \(n\geq 2\) shifts the limiting slope by \(-1\) to yield the exact coefficient \(1/3\) in Eq. \eqref{eq:criticala}.

\section{Evaluation of the moments and error propagation}\label{sec6}

\subsection{Relation to the elliptic expression}

The elementary series and the elliptic expression evaluate the same integral. It is useful to state the convention explicitly, since confusing an elliptic parameter with its square root changes the result.
We use the elliptic integrals of the first kind \cite{Iyer:2006cn} with parameter \(\mathfrak m\),
\[
\begin{aligned}
F(\psi,\mathfrak m)&=\int_0^\psi\frac{d\vartheta}{\sqrt{1-\mathfrak m\sin^2\vartheta}}, \nn
K(\mathfrak m)&=F(\pi/2,\mathfrak m).
\end{aligned}
\tag{6.1}\label{eq:ellipticdefs}
\]
Here \(F\) without indices is the incomplete elliptic integral of the first kind. The indexed \(F_{p,k}\) of Sec. \ref{sec3} are rational integrals.
In the turning-radius form of Iyer and Petters \cite{Iyer:2006cn}, the auxiliary length \(Q\), parameter and amplitude are
\[
\begin{aligned}
Q&=\sqrt{(r_0-2M)(r_0+6M)}, \nn
\mathfrak m&=\frac{Q-r_0+6M}{2Q}, \nn
\psi&=\arcsin\sqrt{\frac{Q+2M-r_0}{Q+6M-r_0}}.
\end{aligned}
\tag{6.2}\label{eq:ellpar}
\]
With the square of their modulus as our parameter, the exact angle reads \cite{Iyer:2006cn}
\[
\alpha=4\sqrt{\frac{r_0}{Q}}\,[K(\mathfrak m)-F(\psi,\mathfrak m)]-\pi.
\tag{6.3}\label{eq:elliptic}
\]
In the flat limit \(\mathfrak m\) tends to zero and \(\psi\) tends to \(\pi/4\). At the photon sphere \(\mathfrak m\) tends to unity while \(\psi\) remains below \(\pi/2\). The divergence then lies in the complete elliptic integral. In the moment representation the same divergence resides in \(J_0\), and every positive moment stays finite. The two forms differ in how they represent the finite part. No comparison of execution times follows from their analytic equivalence.

\subsection{A local series at the removable singularity}

At \(r_0=6M\) the quadratic weight becomes constant and the numerator recurrence is undefined. The integral itself is regular. Close to that radius the problem is the repeated subtraction of nearly equal terms. The first moment gives a measure of the loss. For \(|\xi|<1\), geometric expansion of the integral for \(H\) gives
\[
H(\xi)=1+\frac{\xi}{3}+\frac{\xi^2}{5}+\frac{\xi^3}{7}+\mathcal{O}(\xi^4).
\tag{6.4}\label{eq:seriesH}
\]
Inserting \(a=1-\xi\) into the numerator of Eq. \eqref{eq:first} makes the cancellation explicit,
\[
a+\tfrac12-\tfrac32aH(\xi)=\frac{\xi^2}{5}+\frac{3\xi^3}{35}+\mathcal{O}(\xi^4).
\tag{6.5}\label{eq:smallfirst}
\]
An absolute error in the numerator is magnified by \(1/\xi^2\). The smooth moment itself tends to \(1/5\), so the large amplification is a property of that evaluation formula.

To avoid the division, return to \(D=1-\xi(1-u^2)\). The absolute sum of the binomial integrands is bounded by \(u^{4n}(1-|\xi|)^{-n-1/2}\), which is integrable for every fixed positive \(n\) in the stated interval.
With \(v=u^2\), the coefficient integral for an integer \(k\geq0\) becomes
\[
\begin{aligned}
\int_0^1 u^{4n}(1-u^2)^k\,du&=\frac12\int_0^1 v^{2n-1/2}(1-v)^k\,dv \nn
&=\frac{k!}{(4n+1)(2n+\tfrac32)_k}.
\end{aligned}
\tag{6.6}\label{eq:beta}
\]
The last equality follows by \(k\) integrations by parts, or directly from the beta integral.
Multiplying by the binomial coefficient yields a local series for the same moment,
\[
J_n(a)=\frac{1}{4n+1}\sum_{k=0}^{\infty}\frac{(n+\tfrac12)_k}{(2n+\tfrac32)_k}\xi^k.
\tag{6.7}\label{eq:local}
\]
Denote its terms by \(b_{n,k}\). They can be generated without differencing,
\[
\begin{aligned}
b_{n,0}&=\frac{1}{4n+1}, \nn
b_{n,k+1}&=b_{n,k}\,\xi\,\frac{n+k+\tfrac12}{2n+k+\tfrac32}.
\end{aligned}
\tag{6.8}\label{eq:terms}
\]
The ratio of successive magnitudes is at most \(|\xi|\). For each moment choose a nonnegative integer \(K_n\) and form the finite sum
\[
J_{n,K_n}=\sum_{k=0}^{K_n} b_{n,k}.
\tag{6.9}\label{eq:localsum}
\]
The geometric tail then gives a bound \(e_n\) for each retained moment,
\[
|J_n-J_{n,K_n}|\leq e_n=\frac{|b_{n,K_n+1}|}{1-|\xi|}\leq\frac{|\xi|^{K_n+1}}{(4n+1)(1-|\xi|)}.
\tag{6.10}\label{eq:localerror}
\]
For negative \(\xi\) the series alternates with decreasing magnitudes, so the first omitted magnitude alone suffices. For positive \(\xi\) the partial sum is a lower bound. The series is most useful close to zero, where the finite reduction is sensitive to roundoff. The estimate deteriorates as \(|\xi|\) approaches unity.

\subsection{Combining the two truncations}

If the elementary term is evaluated exactly, a finite local sum for every retained moment gives a second approximation, denoted by \(\widehat\alpha_N\).
Define \(\Delta_N\) as the sum of the weighted local error bounds and \(U_N\) as the orbit-dependent bound on the outer series,
\[
\begin{aligned}
\widehat\alpha_N&=2J_0-\pi+4\sum_{n=1}^N C_ns^n J_{n,K_n}, \nn
\Delta_N&=4\sum_{n=1}^N C_ns^n e_n, \nn
U_N&=\frac{2C_{N+1}s^{N+1}}{(N+1)(1-s)}.
\end{aligned}
\tag{6.11}\label{eq:twoerrors}
\]
The omitted outer terms have a sum between zero and \(U_N\). The error in approximating the retained moments lies between \(-\Delta_N\) and \(+\Delta_N\).
Keeping the sign information gives the enclosure
\[
\widehat\alpha_N-\Delta_N\leq\alpha\leq\widehat\alpha_N+\Delta_N+U_N.
\tag{6.12}\label{eq:twolevel}
\]
When \(\xi\geq0\), positivity allows us to replace the lower endpoint by \(\widehat\alpha_N\). For either sign, one can allocate part of the angular tolerance to \(U_N\) and the balance to \(\Delta_N\). The weights \(C_ns^n\) explain why every moment need not be computed to the same absolute precision.

Roundoff and uncertainty in the input orbit are separate issues. Let \(\widetilde\alpha_N\) be a computed value. Suppose a bound \(e_{\rm ar}\) on \(|\widetilde\alpha_N-\widehat\alpha_N|\) has been established, including the evaluation of the elementary functions, constants, weights and finite sums for the specified orbit.
The triangle inequality then gives
\[
|\widetilde\alpha_N-\alpha|\leq e_{\rm ar}+\Delta_N+U_N.
\tag{6.13}\label{eq:arith}
\]
For example, let \(e_0\) and \(e_\pi\) bound the absolute errors in \(J_0\) and \(\pi\), and let \(\rho_n\) bound the arithmetic error in each entire weighted term, including its coefficient. If \(e_{\rm sum}\) bounds the remaining arithmetic in combining these quantities, one admissible choice is
\[
e_{\rm ar}=2e_0+e_\pi+\sum_{n=1}^N\rho_n+e_{\rm sum}.
\tag{6.14}\label{eq:component}
\]
Outward-rounded interval arithmetic is one way to supply the additional bound. A tolerance on truncation alone cannot certify the digits of a floating-point value. Nor does it limit the change in angle produced by perturbing the impact parameter, which is particularly important close to capture.

\begin{figure}[htbp]
\centering
\includegraphics[width=0.48\textwidth]{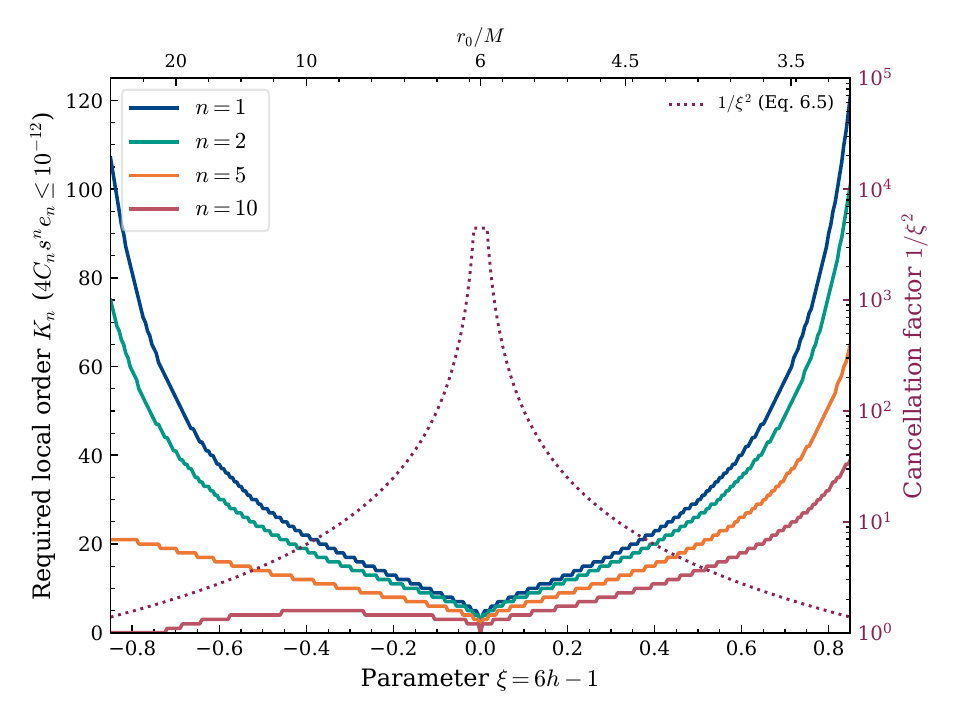}
\includegraphics[width=0.48\textwidth]{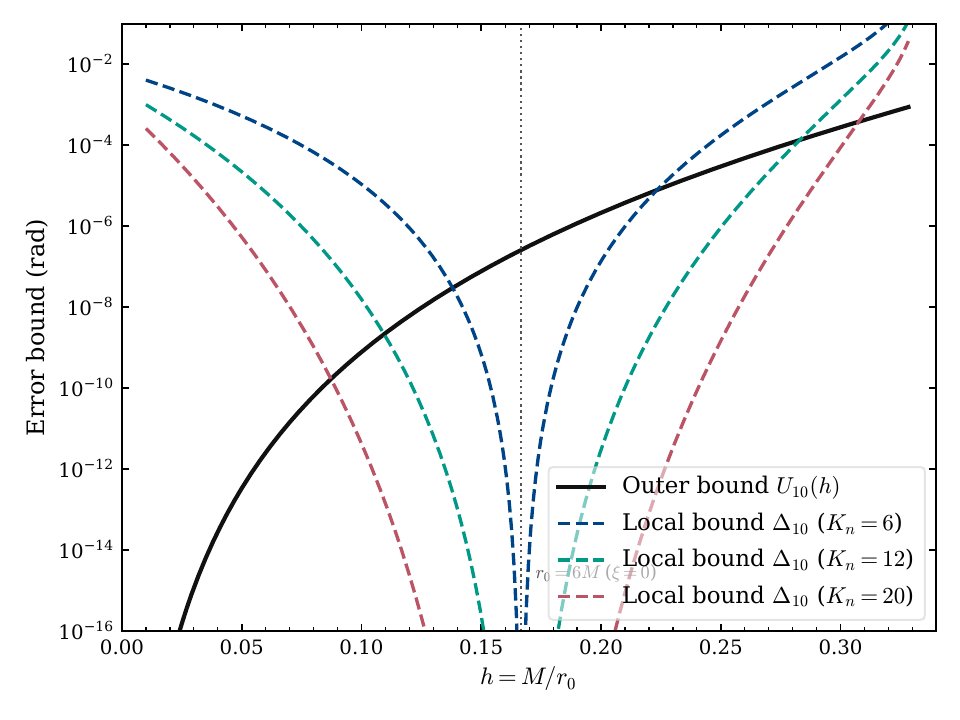}
\caption{Local-series convergence near \(r_0=6M\) and components of the two-level enclosure. The left panel displays the local order \(K_n\) required to satisfy \(4C_n s^n e_n\leq 10^{-12}\) for \(n=1,2,5,10\) versus \(\xi=6h-1\) (with \(r_0/M\) on the upper axis), alongside the \(1/\xi^2\) amplification factor of Eq. \eqref{eq:smallfirst}. Right panel compares the outer bound \(U_{10}(h)\) with the weighted local bound \(\Delta_{10}(h)\) for \(K_n=6,12,20\) across \(h=M/r_0\).}
\label{fig:local}
\end{figure}

Figure \ref{fig:local} summarizes the interplay between the local series around \(r_0=6M\) and the two-level error enclosure. In the left panel, the local truncation order \(K_n\) needed to keep each weighted local error \(4C_n s^n e_n\) at or below \(10^{-12}\) drops to a few terms near \(\xi=0\), precisely where the \(1/\xi^2\) cancellation factor of Eq. \eqref{eq:smallfirst} amplifies roundoff in the finite reduction. Because the outer weights \(C_n s^n\) decay with \(n\), higher moments require progressively smaller \(K_n\) across the entire range. Panel on the right compares the outer bound \(U_{10}(h)\) with the weighted local bound \(\Delta_{10}(h)\) for fixed local orders \(K_n=6,12,\) and \(20\). Near \(r_0=6M\), even a modest \(K_n\) drives \(\Delta_{10}\) far below \(U_{10}\), whereas closer to the endpoints \(h\to 0\) and \(h\to 1/3\) the local series converges more slowly and the finite reduction becomes preferable.

\section{Conclusions}\label{sec7}

The bending angle of a returning Schwarzschild ray diverges at the photon sphere, yet the number of moments required for a fixed absolute accuracy can be chosen independently of the ray. The reason is that the endpoint subtraction leaves an integrable power of the radial variable in every term. Positivity makes each partial sum a lower bound and places the supremum of its error at the critical boundary. We obtained both the exact supremum and a simple upper bound whose ratio to it tends to unity.

The same moments give the weak deflection coefficients through cubic order and the finite constant accompanying the critical logarithm. Near the photon sphere the first moment cancels a logarithmic correction to the elementary part. The remaining moments supply a finite slope whose contribution is needed when changing from closest approach to impact parameter. Near the removable singularity of the recurrence, the local expansion gives a separate bound on coefficient truncation.

A useful next step is to implement the two error bounds with outward rounding and to quantify the precision required in the input impact parameter. Finite source and receiver distances offer a second test. The two radial branches would then have different integration limits, so the location of the largest truncation error would need to be established anew.

\section*{AI use disclosure}
The ChatGPT for Academic Researchers program provided partial support for this work by granting access to OpenAI models. GPT Astra 6.3 were used under the authors' direction to assist in organizing the literature search, exploration and discussion of additional theoretical scenarios, consistency checks, and the manuscript's language edits and organization. For assistance in figure preparation, Google Gemini Neon 4 was used. All AI-assisted outputs were critically reviewed and evaluated, independently verified, and revised by the author when necessary. The author takes full responsibility for the originality, scientific accuracy, interpretations, and integrity of the manuscript.

\begin{acknowledgments}
R. P. and A. \"O. acknowledge the networking support from the COST Actions CA22113 -- Fundamental challenges in theoretical physics (THEORY-CHALLENGES), CA23130 -- Bridging high and low energies in search of quantum gravity (BridgeQG), CA23115 -- Relativistic Quantum Information (RQI), CA24139 -- Superfluid Condensates in Astrophysics and Laboratory Experiments (SCALES), and CA24149 -- Extreme Plasma Network for Advanced Discovery (EXPAND), all funded by COST (European Cooperation in Science and Technology). R. P. and A. \"O. also acknowledge EMU, T\"UB\.ITAK, ULAKB\.IM (T\"urkiye), and SCOAP\(^3\) (Switzerland) for their support.
\end{acknowledgments}

\bibliography{ref}

@article{Iyer:2006cn,
    author = "Iyer, Savitri V. and Petters, Arlie O.",
    title = "{Light's bending angle due to black holes: From the photon sphere to infinity}",
    eprint = "gr-qc/0611086",
    archivePrefix = "arXiv",
    doi = "10.1007/s10714-007-0481-8",
    journal = "Gen. Rel. Grav.",
    volume = "39",
    pages = "1563--1582",
    year = "2007"
}

@article{Cieslik:2022uki,
    author = "Cie{\'s}lik, Adam and Mach, Patryk",
    title = "{Revisiting timelike and null geodesics in the Schwarzschild spacetime: general expressions in terms of Weierstrass elliptic functions}",
    eprint = "2203.12401",
    archivePrefix = "arXiv",
    primaryClass = "gr-qc",
    doi = "10.1088/1361-6382/ac95f2",
    journal = "Class. Quant. Grav.",
    volume = "39",
    number = "22",
    pages = "225003",
    year = "2022"
}

@article{Li:2024oke,
    author = "Li, Zhao and Guo, Xiao and Liu, Tan and Zhu, Tao and Zhao, Wen",
    title = "{Schwarzschild lensing from geodesic deviation}",
    eprint = "2409.06281",
    archivePrefix = "arXiv",
    primaryClass = "gr-qc",
    doi = "10.1088/1475-7516/2025/01/092",
    journal = "JCAP",
    volume = "01",
    pages = "092",
    year = "2025"
}

@article{Qiao:2022jlu,
    author = "Qiao, Chen-Kai and Li, Ming",
    title = "{Geometric approach to circular photon orbits and black hole shadows}",
    eprint = "2204.07297",
    archivePrefix = "arXiv",
    primaryClass = "gr-qc",
    doi = "10.1103/PhysRevD.106.L021501",
    journal = "Phys. Rev. D",
    volume = "106",
    number = "2",
    pages = "L021501",
    year = "2022"
}

@article{Qiao:2022hfv,
    author = "Qiao, Chen-Kai",
    title = "{Curvatures, photon spheres, and black hole shadows}",
    eprint = "2208.01771",
    archivePrefix = "arXiv",
    primaryClass = "gr-qc",
    doi = "10.1103/PhysRevD.106.084060",
    journal = "Phys. Rev. D",
    volume = "106",
    number = "8",
    pages = "084060",
    year = "2022"
}

@article{Gralla:2019xty,
    author = "Gralla, Samuel E. and Holz, Daniel E. and Wald, Robert M.",
    title = "{Black Hole Shadows, Photon Rings, and Lensing Rings}",
    eprint = "1906.00873",
    archivePrefix = "arXiv",
    primaryClass = "astro-ph.HE",
    doi = "10.1103/PhysRevD.100.024018",
    journal = "Phys. Rev. D",
    volume = "100",
    number = "2",
    pages = "024018",
    year = "2019"
}

@article{Bisnovatyi-Kogan:2022ujt,
    author = "Bisnovatyi-Kogan, Gennady S. and Tsupko, Oleg Yu.",
    title = "{Analytical study of higher-order ring images of the accretion disk around a black hole}",
    eprint = "2201.01716",
    archivePrefix = "arXiv",
    primaryClass = "gr-qc",
    doi = "10.1103/PhysRevD.105.064040",
    journal = "Phys. Rev. D",
    volume = "105",
    number = "6",
    pages = "064040",
    year = "2022"
}

@article{Tsupko:2022kwi,
    author = "Tsupko, Oleg Yu.",
    title = "{Shape of higher-order images of equatorial emission rings around a Schwarzschild black hole: Analytical description with polar curves}",
    eprint = "2208.02084",
    archivePrefix = "arXiv",
    primaryClass = "gr-qc",
    doi = "10.1103/PhysRevD.106.064033",
    journal = "Phys. Rev. D",
    volume = "106",
    number = "6",
    pages = "064033",
    year = "2022"
}

@article{Kocherlakota:2024hyq,
    author = "Kocherlakota, Prashant and Rezzolla, Luciano and Roy, Rittick and Wielgus, Maciek",
    title = "{Hotspots and photon rings in spherically symmetric space{\textendash}times}",
    eprint = "2403.08862",
    archivePrefix = "arXiv",
    primaryClass = "astro-ph.HE",
    doi = "10.1093/mnras/stae1321",
    journal = "Mon. Not. Roy. Astron. Soc.",
    volume = "531",
    number = "3",
    pages = "3606--3641",
    year = "2024"
}

@article{Tsupko:2025hhf,
    author = "Tsupko, Oleg Yu. and Aratore, Fabio and Perlick, Volker",
    title = "{Overlapping of photon rings in black hole imaging}",
    eprint = "2510.22804",
    archivePrefix = "arXiv",
    primaryClass = "gr-qc",
    doi = "10.1103/3brg-8sqr",
    journal = "Phys. Rev. D",
    volume = "113",
    number = "2",
    pages = "024017",
    year = "2026"
}

@article{Gralla:2020yvo,
    author = "Gralla, Samuel E. and Lupsasca, Alexandru",
    title = "{Observable shape of black hole photon rings}",
    eprint = "2007.10336",
    archivePrefix = "arXiv",
    primaryClass = "gr-qc",
    doi = "10.1103/PhysRevD.102.124003",
    journal = "Phys. Rev. D",
    volume = "102",
    number = "12",
    pages = "124003",
    year = "2020"
}

@article{Wielgus:2021peu,
    author = "Wielgus, Maciek",
    title = "{Photon rings of spherically symmetric black holes and robust tests of non-Kerr metrics}",
    eprint = "2109.10840",
    archivePrefix = "arXiv",
    primaryClass = "gr-qc",
    doi = "10.1103/PhysRevD.104.124058",
    journal = "Phys. Rev. D",
    volume = "104",
    number = "12",
    pages = "124058",
    year = "2021"
}

@article{Aratore:2024bro,
    author = "Aratore, Fabio and Tsupko, Oleg Yu. and Perlick, Volker",
    title = "{Constraining spherically symmetric metrics by the gap between photon rings}",
    eprint = "2402.14733",
    archivePrefix = "arXiv",
    primaryClass = "gr-qc",
    doi = "10.1103/PhysRevD.109.124057",
    journal = "Phys. Rev. D",
    volume = "109",
    number = "12",
    pages = "124057",
    year = "2024"
}

@article{Johnson:2019ljv,
    author = "Johnson, Michael D. and others",
    title = "{Universal interferometric signatures of a black hole{\textquoteright}s photon ring}",
    eprint = "1907.04329",
    archivePrefix = "arXiv",
    primaryClass = "astro-ph.IM",
    doi = "10.1126/sciadv.aaz1310",
    journal = "Sci. Adv.",
    volume = "6",
    number = "12",
    pages = "eaaz1310",
    year = "2020"
}

@article{Gralla:2020nwp,
    author = "Gralla, Samuel E.",
    title = "{Measuring the shape of a black hole photon ring}",
    eprint = "2005.03856",
    archivePrefix = "arXiv",
    primaryClass = "astro-ph.HE",
    doi = "10.1103/PhysRevD.102.044017",
    journal = "Phys. Rev. D",
    volume = "102",
    number = "4",
    pages = "044017",
    year = "2020"
}

@article{Vincent:2022fwj,
    author = "Vincent, Frederic H. and Gralla, Samuel E. and Lupsasca, Alexandru and Wielgus, Maciek",
    title = "{Images and photon ring signatures of thick disks around black holes}",
    eprint = "2206.12066",
    archivePrefix = "arXiv",
    primaryClass = "astro-ph.HE",
    doi = "10.1051/0004-6361/202244339",
    journal = "Astron. Astrophys.",
    volume = "667",
    pages = "A170",
    year = "2022"
}

@article{Jia:2020xbc,
    author = "Jia, Junji",
    title = "{The perturbative approach for the weak deflection angle}",
    eprint = "2001.02038",
    archivePrefix = "arXiv",
    primaryClass = "gr-qc",
    doi = "10.1140/epjc/s10052-020-7796-y",
    journal = "Eur. Phys. J. C",
    volume = "80",
    number = "3",
    pages = "242",
    year = "2020"
}

@article{Sasaki:2020kmg,
    author = "Sasaki, Tadashi and Suzuki, Hisao",
    title = "{Bending of light and inhomogeneous Picard{\textendash}Fuchs equation}",
    eprint = "2009.03713",
    archivePrefix = "arXiv",
    primaryClass = "hep-th",
    doi = "10.1088/1361-6382/ac0456",
    journal = "Class. Quant. Grav.",
    volume = "38",
    number = "13",
    pages = "135030",
    year = "2021"
}

@article{Pantig:2026zbk,
    author = {Pantig, Reggie C. and {\"O}vg{\"u}n, Ali},
    title = "{Phase-plane formulation of weak gravitational deflection in static spherical spacetimes}",
    eprint = "2608.12423",
    archivePrefix = "arXiv",
    primaryClass = "gr-qc",
    doi = "10.1140/epjc/s10052-026-16566-3",
    journal = "Eur. Phys. J. C",
    volume = "86",
    number = "11",
    pages = "1265",
    year = "2026"
}

@article{Tsukamoto:2016jzh,
    author = "Tsukamoto, Naoki",
    title = "{Deflection angle in the strong deflection limit in a general asymptotically flat, static, spherically symmetric spacetime}",
    eprint = "1612.08251",
    archivePrefix = "arXiv",
    primaryClass = "gr-qc",
    doi = "10.1103/PhysRevD.95.064035",
    journal = "Phys. Rev. D",
    volume = "95",
    number = "6",
    pages = "064035",
    year = "2017"
}

@article{Jia:2020qzt,
    author = "Jia, Junji and Huang, Ke",
    title = "{Perturbative deflection angle, gravitational lensing in the strong field limit and the black hole shadow}",
    eprint = "2011.08084",
    archivePrefix = "arXiv",
    primaryClass = "gr-qc",
    doi = "10.1140/epjc/s10052-021-09026-7",
    journal = "Eur. Phys. J. C",
    volume = "81",
    number = "3",
    pages = "242",
    year = "2021"
}

@article{Tsukamoto:2022tmm,
    author = "Tsukamoto, Naoki",
    title = {{Affine perturbation series of the deflection angle of a ray near the photon sphere of a Reissner-Nordstr{\"o}m black hole}},
    eprint = "2208.10197",
    archivePrefix = "arXiv",
    primaryClass = "gr-qc",
    doi = "10.1103/PhysRevD.106.084025",
    journal = "Phys. Rev. D",
    volume = "106",
    number = "8",
    pages = "084025",
    year = "2022"
}

@article{Tsukamoto:2022uoz,
    author = "Tsukamoto, Naoki",
    title = "{Gravitational lensing by using the 0th order of affine perturbation series of the deflection angle of a ray near a photon sphere}",
    eprint = "2211.04239",
    archivePrefix = "arXiv",
    primaryClass = "gr-qc",
    doi = "10.1140/epjc/s10052-023-11419-9",
    journal = "Eur. Phys. J. C",
    volume = "83",
    number = "4",
    pages = "284",
    year = "2023"
}

@article{Amore:2006pi,
    author = "Amore, Paolo and Arceo Diaz, Santiago",
    title = "{Analytical formulas for gravitational lensing}",
    eprint = "gr-qc/0602106",
    archivePrefix = "arXiv",
    doi = "10.1103/PhysRevD.73.083004",
    journal = "Phys. Rev. D",
    volume = "73",
    pages = "083004",
    year = "2006"
}

@article{Barlow:2017uty,
    author = "Barlow, Nathaniel S. and Weinstein, Steven J. and Faber, Joshua A.",
    title = "{An asymptotically consistent approximant for the equatorial bending angle of light due to Kerr black holes}",
    eprint = "1701.05828",
    archivePrefix = "arXiv",
    primaryClass = "gr-qc",
    doi = "10.1088/1361-6382/aa7538",
    journal = "Class. Quant. Grav.",
    volume = "34",
    number = "13",
    pages = "135017",
    year = "2017"
}

@article{Beachley:2018tux,
    author = "Beachley, Ryne J. and Mistysyn, Morgan and Faber, Joshua A. and Weinstein, Steven J. and Barlow, Nathaniel S.",
    title = "{Accurate closed-form trajectories of light around a Kerr black hole using asymptotic approximants}",
    eprint = "1807.00055",
    archivePrefix = "arXiv",
    primaryClass = "gr-qc",
    doi = "10.1088/1361-6382/aae0cd",
    journal = "Class. Quant. Grav.",
    volume = "35",
    number = "20",
    pages = "205009",
    year = "2018",
    note = "[Erratum: Class.Quant.Grav. 35, 229501 (2018)]"
}

@article{Page:2026xew,
    author = "Page, Don N.",
    title = "{Two-point Pad{\'e} approximants for the deflection of light in the Schwarzschild black hole spacetime geometry}",
    eprint = "2604.19952",
    archivePrefix = "arXiv",
    primaryClass = "gr-qc",
    doi = "10.1103/3y31-xxvk",
    journal = "Phys. Rev. D",
    volume = "114",
    number = "8",
    pages = "084015",
    year = "2026"
}

@article{DeFalco:2016yox,
    author = "De Falco, Vittorio and Falanga, Maurizio and Stella, Luigi",
    title = "{Approximate analytical calculations of photon geodesics in the Schwarzschild metric}",
    eprint = "1608.04574",
    archivePrefix = "arXiv",
    primaryClass = "astro-ph.HE",
    doi = "10.1051/0004-6361/201629075",
    journal = "Astron. Astrophys.",
    volume = "595",
    pages = "A38",
    year = "2016"
}

@article{Poutanen:2019tcd,
    author = "Poutanen, Juri",
    title = "{Accurate analytic formula for light bending in Schwarzschild metric}",
    eprint = "1909.05732",
    archivePrefix = "arXiv",
    primaryClass = "astro-ph.HE",
    doi = "10.1051/0004-6361/202037471",
    journal = "Astron. Astrophys.",
    volume = "640",
    pages = "A24",
    year = "2020"
}

@article{Loktev:2021nhk,
    author = "Loktev, Vladislav and Veledina, Alexandra and Poutanen, Juri",
    title = "{Analytical techniques for polarimetric imaging of accretion flows in the Schwarzschild metric}",
    eprint = "2109.04827",
    archivePrefix = "arXiv",
    primaryClass = "astro-ph.HE",
    doi = "10.1051/0004-6361/202142360",
    journal = "Astron. Astrophys.",
    volume = "660",
    pages = "A25",
    year = "2022"
}

@article{Ishihara:2016vdc,
    author = "Ishihara, Asahi and Suzuki, Yusuke and Ono, Toshiaki and Kitamura, Takao and Asada, Hideki",
    title = "{Gravitational bending angle of light for finite distance and the Gauss-Bonnet theorem}",
    eprint = "1604.08308",
    archivePrefix = "arXiv",
    primaryClass = "gr-qc",
    doi = "10.1103/PhysRevD.94.084015",
    journal = "Phys. Rev. D",
    volume = "94",
    number = "8",
    pages = "084015",
    year = "2016"
}

@article{Ishihara:2016sfv,
    author = "Ishihara, Asahi and Suzuki, Yusuke and Ono, Toshiaki and Asada, Hideki",
    title = "{Finite-distance corrections to the gravitational bending angle of light in the strong deflection limit}",
    eprint = "1612.04044",
    archivePrefix = "arXiv",
    primaryClass = "gr-qc",
    doi = "10.1103/PhysRevD.95.044017",
    journal = "Phys. Rev. D",
    volume = "95",
    number = "4",
    pages = "044017",
    year = "2017"
}

@article{Ono:2019hkw,
    author = "Ono, Toshiaki and Asada, Hideki",
    title = "{The effects of finite distance on the gravitational deflection angle of light}",
    eprint = "1906.02414",
    archivePrefix = "arXiv",
    primaryClass = "gr-qc",
    doi = "10.3390/universe5110218",
    journal = "Universe",
    volume = "5",
    number = "11",
    pages = "218",
    year = "2019"
}

@article{Arakida:2017hrm,
    author = "Arakida, Hideyoshi",
    title = "{Light deflection and Gauss{\textendash}Bonnet theorem: definition of total deflection angle and its applications}",
    eprint = "1708.04011",
    archivePrefix = "arXiv",
    primaryClass = "gr-qc",
    doi = "10.1007/s10714-018-2368-2",
    journal = "Gen. Rel. Grav.",
    volume = "50",
    number = "5",
    pages = "48",
    year = "2018"
}

@article{Takizawa:2020egm,
    author = "Takizawa, Keita and Ono, Toshiaki and Asada, Hideki",
    title = "{Gravitational deflection angle of light: Definition by an observer and its application to an asymptotically nonflat spacetime}",
    eprint = "2001.03290",
    archivePrefix = "arXiv",
    primaryClass = "gr-qc",
    doi = "10.1103/PhysRevD.101.104032",
    journal = "Phys. Rev. D",
    volume = "101",
    number = "10",
    pages = "104032",
    year = "2020"
}

@article{Huang:2020trl,
    author = "Huang, Ke and Jia, Junji",
    title = "{Perturbative deflection angle for signal with finite distance and general velocities}",
    eprint = "2003.08250",
    archivePrefix = "arXiv",
    primaryClass = "gr-qc",
    doi = "10.1088/1475-7516/2020/08/016",
    journal = "JCAP",
    volume = "08",
    pages = "016",
    year = "2020"
}

@article{Duan:2023gvm,
    author = "Duan, Yujie and Lin, Siyan and Jia, Junji",
    title = "{Deflection and gravitational lensing with finite distance effect in the strong deflection limit in stationary and axisymmetric spacetimes}",
    eprint = "2304.07496",
    archivePrefix = "arXiv",
    primaryClass = "gr-qc",
    doi = "10.1088/1475-7516/2023/07/036",
    journal = "JCAP",
    volume = "07",
    pages = "036",
    year = "2023"
}

@article{Lim:2016lqv,
    author = "Lim, Yen-Kheng and Wang, Qing-hai",
    title = "{Exact gravitational lensing in conformal gravity and Schwarzschild{\textendash}de Sitter spacetime}",
    eprint = "1609.07633",
    archivePrefix = "arXiv",
    primaryClass = "gr-qc",
    doi = "10.1103/PhysRevD.95.024004",
    journal = "Phys. Rev. D",
    volume = "95",
    number = "2",
    pages = "024004",
    year = "2017"
}

@article{Butcher:2016yrs,
    author = "Butcher, Luke M.",
    title = "{No practical lensing by Lambda: Deflection of light in the Schwarzschild{\textendash}de Sitter spacetime}",
    eprint = "1602.02751",
    archivePrefix = "arXiv",
    primaryClass = "gr-qc",
    doi = "10.1103/PhysRevD.94.083011",
    journal = "Phys. Rev. D",
    volume = "94",
    number = "8",
    pages = "083011",
    year = "2016"
}

@article{Takizawa:2020dja,
    author = "Takizawa, Keita and Ono, Toshiaki and Asada, Hideki",
    title = "{Gravitational lens without asymptotic flatness: Its application to the Weyl gravity}",
    eprint = "2006.00682",
    archivePrefix = "arXiv",
    primaryClass = "gr-qc",
    doi = "10.1103/PhysRevD.102.064060",
    journal = "Phys. Rev. D",
    volume = "102",
    number = "6",
    pages = "064060",
    year = "2020"
}

@article{Li:2021qei,
    author = "Li, Zixiao and Liu, Haotian and Jia, Junji",
    title = "{Deflection and gravitational lensing of null and timelike signals in general asymptotically (anti{\textendash})de Sitter spacetimes}",
    eprint = "2107.11616",
    archivePrefix = "arXiv",
    primaryClass = "gr-qc",
    doi = "10.1103/PhysRevD.104.084027",
    journal = "Phys. Rev. D",
    volume = "104",
    number = "8",
    pages = "084027",
    year = "2021"
}

@article{He:2022yhp,
    author = "He, Jinhong and Wang, Qianchuan and Hu, Qiyue and Feng, Li and Jia, Junji",
    title = "{Deflection in higher dimensional spacetime and asymptotically non-flat spacetimes}",
    eprint = "2210.00938",
    archivePrefix = "arXiv",
    primaryClass = "gr-qc",
    doi = "10.1088/1361-6382/acbade",
    journal = "Class. Quant. Grav.",
    volume = "40",
    number = "6",
    pages = "065006",
    year = "2023"
}

@article{Ono:2017pie,
    author = "Ono, Toshiaki and Ishihara, Asahi and Asada, Hideki",
    title = "{Gravitomagnetic bending angle of light with finite-distance corrections in stationary axisymmetric spacetimes}",
    eprint = "1704.05615",
    archivePrefix = "arXiv",
    primaryClass = "gr-qc",
    doi = "10.1103/PhysRevD.96.104037",
    journal = "Phys. Rev. D",
    volume = "96",
    number = "10",
    pages = "104037",
    year = "2017"
}

@article{Gralla:2019ceu,
    author = "Gralla, Samuel E. and Lupsasca, Alexandru",
    title = "{Null geodesics of the Kerr exterior}",
    eprint = "1910.12881",
    archivePrefix = "arXiv",
    primaryClass = "gr-qc",
    doi = "10.1103/PhysRevD.101.044032",
    journal = "Phys. Rev. D",
    volume = "101",
    number = "4",
    pages = "044032",
    year = "2020"
}

@article{Gralla:2019drh,
    author = "Gralla, Samuel E. and Lupsasca, Alexandru",
    title = "{Lensing by Kerr Black Holes}",
    eprint = "1910.12873",
    archivePrefix = "arXiv",
    primaryClass = "gr-qc",
    doi = "10.1103/PhysRevD.101.044031",
    journal = "Phys. Rev. D",
    volume = "101",
    number = "4",
    pages = "044031",
    year = "2020"
}

@article{Cieslik:2023qdc,
    author = "Cie{\'s}lik, Adam and Hackmann, Eva and Mach, Patryk",
    title = "{Kerr geodesics in terms of Weierstrass elliptic functions}",
    eprint = "2305.07771",
    archivePrefix = "arXiv",
    primaryClass = "gr-qc",
    doi = "10.1103/PhysRevD.108.024056",
    journal = "Phys. Rev. D",
    volume = "108",
    number = "2",
    pages = "024056",
    year = "2023"
}

@article{Hsiao:2019ohy,
    author = "Hsiao, You-Wei and Lee, Da-Shin and Lin, Chi-Yong",
    title = "{Equatorial light bending around Kerr-Newman black holes}",
    eprint = "1910.04372",
    archivePrefix = "arXiv",
    primaryClass = "gr-qc",
    doi = "10.1103/PhysRevD.101.064070",
    journal = "Phys. Rev. D",
    volume = "101",
    number = "6",
    pages = "064070",
    year = "2020"
}

@article{Wang:2022ouq,
    author = "Wang, Chen-Yu and Lee, Da-Shin and Lin, Chi-Yong",
    title = "{Null and timelike geodesics in the Kerr-Newman black hole exterior}",
    eprint = "2208.11906",
    archivePrefix = "arXiv",
    primaryClass = "gr-qc",
    doi = "10.1103/PhysRevD.106.084048",
    journal = "Phys. Rev. D",
    volume = "106",
    number = "8",
    pages = "084048",
    year = "2022"
}

@article{Chen:2024oyv,
    author = "Chen, Bo-Ruei and Hsieh, Tien and Lee, Da-Shin",
    title = "{Null geodesics in extremal Kerr-Newman black holes}",
    eprint = "2411.00458",
    archivePrefix = "arXiv",
    primaryClass = "gr-qc",
    doi = "10.1103/PhysRevD.111.024058",
    journal = "Phys. Rev. D",
    volume = "111",
    number = "2",
    pages = "024058",
    year = "2025"
}

@article{Hsieh:2021scb,
    author = "Hsieh, Tien and Lee, Da-Shin and Lin, Chi-Yong",
    title = "{Strong gravitational lensing by Kerr and Kerr-Newman black holes}",
    eprint = "2101.09008",
    archivePrefix = "arXiv",
    primaryClass = "gr-qc",
    doi = "10.1103/PhysRevD.103.104063",
    journal = "Phys. Rev. D",
    volume = "103",
    number = "10",
    pages = "104063",
    year = "2021"
}

@article{Hsieh:2021rru,
    author = "Hsieh, Tien and Lee, Da-Shin and Lin, Chi-Yong",
    title = "{Gravitational time delay effects by Kerr and Kerr-Newman black holes in strong field limits}",
    eprint = "2108.05006",
    archivePrefix = "arXiv",
    primaryClass = "gr-qc",
    doi = "10.1103/PhysRevD.104.104013",
    journal = "Phys. Rev. D",
    volume = "104",
    number = "10",
    pages = "104013",
    year = "2021"
}

@article{Liu:2015zou,
    author = "Liu, Xionghui and Jia, Junji and Yang, Nan",
    title = "{Gravitational lensing of massive particles in Schwarzschild gravity}",
    eprint = "1512.04037",
    archivePrefix = "arXiv",
    primaryClass = "gr-qc",
    doi = "10.1088/0264-9381/33/17/175014",
    journal = "Class. Quant. Grav.",
    volume = "33",
    number = "17",
    pages = "175014",
    year = "2016"
}

@article{Li:2019qyb,
    author = "Li, Zonghai and Jia, Junji",
    title = "{The finite-distance gravitational deflection of massive particles in stationary spacetime: a Jacobi metric approach}",
    eprint = "1912.05194",
    archivePrefix = "arXiv",
    primaryClass = "gr-qc",
    doi = "10.1140/epjc/s10052-020-7665-8",
    journal = "Eur. Phys. J. C",
    volume = "80",
    number = "2",
    pages = "157",
    year = "2020"
}

@article{Bisnovatyi-Kogan:2017kii,
    author = "Bisnovatyi-Kogan, Gennady S. and Tsupko, Oleg Yu.",
    title = "{Gravitational Lensing in Presence of Plasma: Strong Lens Systems, Black Hole Lensing and Shadow}",
    eprint = "1905.06615",
    archivePrefix = "arXiv",
    primaryClass = "gr-qc",
    doi = "10.3390/universe3030057",
    journal = "Universe",
    volume = "3",
    number = "3",
    pages = "57",
    year = "2017"
}

@article{Takizawa:2021gdp,
    author = "Takizawa, Keita and Asada, Hideki",
    title = "{Iterative solutions for the gravitational lens equation in the strong deflection limit}",
    eprint = "2103.10649",
    archivePrefix = "arXiv",
    primaryClass = "gr-qc",
    doi = "10.1103/PhysRevD.103.104039",
    journal = "Phys. Rev. D",
    volume = "103",
    pages = "104039",
    year = "2021"
}

@article{Tsukamoto:2016oca,
    author = "Tsukamoto, Naoki and Gong, Yungui",
    title = "{Retrolensing by a charged black hole}",
    eprint = "1612.08250",
    archivePrefix = "arXiv",
    primaryClass = "gr-qc",
    doi = "10.1103/PhysRevD.95.064034",
    journal = "Phys. Rev. D",
    volume = "95",
    number = "6",
    pages = "064034",
    year = "2017"
}

@article{Tsukamoto:2017edq,
    author = "Tsukamoto, Naoki",
    title = "{Retrolensing by a wormhole at deflection angles {\ensuremath{\pi}} and 3{\ensuremath{\pi}}}",
    eprint = "1701.09169",
    archivePrefix = "arXiv",
    primaryClass = "gr-qc",
    doi = "10.1103/PhysRevD.95.084021",
    journal = "Phys. Rev. D",
    volume = "95",
    number = "8",
    pages = "084021",
    year = "2017"
}

@article{Tsukamoto:2021fsz,
    author = "Tsukamoto, Naoki",
    title = {{Gravitational lensing by a photon sphere in a Reissner-Nordstr{\"o}m naked singularity spacetime in strong deflection limits}},
    eprint = "2107.07146",
    archivePrefix = "arXiv",
    primaryClass = "gr-qc",
    doi = "10.1103/PhysRevD.104.124016",
    journal = "Phys. Rev. D",
    volume = "104",
    number = "12",
    pages = "124016",
    year = "2021"
}

@article{Tsukamoto:2021caq,
    author = "Tsukamoto, Naoki",
    title = "{Gravitational lensing by two photon spheres in a black-bounce spacetime in strong deflection limits}",
    eprint = "2105.14336",
    archivePrefix = "arXiv",
    primaryClass = "gr-qc",
    doi = "10.1103/PhysRevD.104.064022",
    journal = "Phys. Rev. D",
    volume = "104",
    number = "6",
    pages = "064022",
    year = "2021"
}

@article{Guo:2022muy,
    author = "Guo, Guangzhou and Jiang, Xin and Wang, Peng and Wu, Houwen",
    title = "{Gravitational lensing by black holes with multiple photon spheres}",
    eprint = "2204.13948",
    archivePrefix = "arXiv",
    primaryClass = "gr-qc",
    reportNumber = "CTP-SCU/2022007",
    doi = "10.1103/PhysRevD.105.124064",
    journal = "Phys. Rev. D",
    volume = "105",
    number = "12",
    pages = "124064",
    year = "2022"
}

@article{Tsukamoto:2021lpm,
    author = "Tsukamoto, Naoki",
    title = {{Retrolensing by light rays slightly inside and outside of a photon sphere around a Reissner-Nordstr{\"o}m naked singularity}},
    eprint = "2109.00495",
    archivePrefix = "arXiv",
    primaryClass = "gr-qc",
    doi = "10.1103/PhysRevD.105.024009",
    journal = "Phys. Rev. D",
    volume = "105",
    number = "2",
    pages = "024009",
    year = "2022"
}

@article{Tsukamoto:2022vkt,
    author = "Tsukamoto, Naoki",
    title = "{Retrolensing by two photon spheres of a black-bounce spacetime}",
    eprint = "2202.09641",
    archivePrefix = "arXiv",
    primaryClass = "gr-qc",
    doi = "10.1103/PhysRevD.105.084036",
    journal = "Phys. Rev. D",
    volume = "105",
    number = "8",
    pages = "084036",
    year = "2022"
}

@article{Tsukamoto:2016qro,
    author = "Tsukamoto, Naoki",
    title = "{Strong deflection limit analysis and gravitational lensing of an Ellis wormhole}",
    eprint = "1607.07022",
    archivePrefix = "arXiv",
    primaryClass = "gr-qc",
    doi = "10.1103/PhysRevD.94.124001",
    journal = "Phys. Rev. D",
    volume = "94",
    number = "12",
    pages = "124001",
    year = "2016"
}

@article{Tsukamoto:2021apr,
    author = "Tsukamoto, Naoki",
    title = "{Gravitational lensing by a Bronnikov-Kim wormhole under a weak-field approximation and in a strong deflection limit}",
    eprint = "2111.13501",
    archivePrefix = "arXiv",
    primaryClass = "gr-qc",
    doi = "10.1103/PhysRevD.105.064013",
    journal = "Phys. Rev. D",
    volume = "105",
    number = "6",
    pages = "064013",
    year = "2022"
}

@article{Tsukamoto:2020uay,
    author = "Tsukamoto, Naoki",
    title = "{Nonlogarithmic divergence of a deflection angle by a marginally unstable photon sphere of the Damour-Solodukhin wormhole in a strong deflection limit}",
    eprint = "2004.00822",
    archivePrefix = "arXiv",
    primaryClass = "gr-qc",
    doi = "10.1103/PhysRevD.101.104021",
    journal = "Phys. Rev. D",
    volume = "101",
    number = "10",
    pages = "104021",
    year = "2020",
    note = "[Erratum: Phys.Rev.D 106, 049901 (2020), Erratum: Phys.Rev.D 106, 049901 (2022)]"
}

@article{Tsukamoto:2020bjm,
    author = "Tsukamoto, Naoki",
    title = "{Gravitational lensing in the Simpson-Visser black-bounce spacetime in a strong deflection limit}",
    eprint = "2011.03932",
    archivePrefix = "arXiv",
    primaryClass = "gr-qc",
    doi = "10.1103/PhysRevD.103.024033",
    journal = "Phys. Rev. D",
    volume = "103",
    number = "2",
    pages = "024033",
    year = "2021"
}

@article{Tsukamoto:2020iez,
    author = "Tsukamoto, Naoki",
    title = "{Deflection angle of a light ray reflected by a general marginally unstable photon sphere in a strong deflection limit}",
    eprint = "2008.12244",
    archivePrefix = "arXiv",
    primaryClass = "gr-qc",
    doi = "10.1103/PhysRevD.102.104029",
    journal = "Phys. Rev. D",
    volume = "102",
    number = "10",
    pages = "104029",
    year = "2020"
}

@article{Sasaki:2025web,
    author = "Sasaki, Tadashi",
    title = {{Strong gravitational lensing by a Reissner-Nordstr{\"o}m naked singularity with a marginally unstable photon sphere}},
    eprint = "2504.00355",
    archivePrefix = "arXiv",
    primaryClass = "gr-qc",
    doi = "10.1103/7r5r-nlcj",
    journal = "Phys. Rev. D",
    volume = "112",
    number = "2",
    pages = "024072",
    year = "2025"
}

@article{Tsukamoto:2025hbz,
    author = "Tsukamoto, Naoki",
    title = "{Gravitational lensing inside and outside of a marginally unstable photon sphere in a general, static, spherically symmetric, and asymptotically-flat spacetime in strong deflection limits}",
    eprint = "2512.01688",
    archivePrefix = "arXiv",
    primaryClass = "gr-qc",
    doi = "10.1103/5yth-yfxt",
    journal = "Phys. Rev. D",
    volume = "113",
    number = "10",
    pages = "104016",
    year = "2026"
}

@article{Igata:2026ivq,
    author = "Igata, Takahisa and Sasaki, Tadashi and Tsukamoto, Naoki",
    title = "{Strong-deflection expansion of the deflection angle near a degenerate photon sphere}",
    eprint = "2603.08778",
    archivePrefix = "arXiv",
    primaryClass = "gr-qc",
    doi = "10.1103/b47c-8rdg",
    journal = "Phys. Rev. D",
    volume = "113",
    number = "10",
    pages = "104022",
    year = "2026"
}

\end{document}